\documentclass[letterpaper,twocolumn,10pt]{article}
\PassOptionsToPackage{hyphens}{url}
\usepackage[style=base]{caption}
\usepackage[10pt,nocopyright]{sigmin}
\catcode`\D=12

\catcode`\D=11
\PassOptionsToPackage{pdfa, breaklinks, pdfborder={0 0 0}}{hyperref}
\usepackage[a-2b,mathxmp]{pdfx}
\usepackage[square,comma,numbers,sort&compress]{natbib}
\usepackage{subcaption}
\usepackage{times}
\usepackage[T2A, T1]{fontenc}
\usepackage{mathptmx}
\usepackage{relsize}

\usepackage{microtype}
\usepackage{iris}
\usepackage{pftools}
\usepackage{xfrac}
\usepackage{fontawesome}
\input{glyphtounicode}
\usepackage[normalem]{ulem}
\usepackage{multiaudience}
\usepackage{xcolor}
\usepackage{pifont}
\usepackage{stmaryrd}

\usepackage{pgfplots}
\pgfplotsset{width=10cm,compat=1.9}
\graphicspath{ {img/} }

\usepackage{tikz}
\usetikzlibrary{arrows,arrows.meta,shapes.geometric,decorations.pathreplacing,calc,positioning,matrix,tikzmark,intersections,shadows}
\usepackage{amsmath}
\usepackage{amsthm}
\usepackage{amssymb}
\usepackage{hyperref}
\usepackage{xspace}
\usepackage{booktabs}
\usepackage{multirow}
\usepackage{verbatim}
\usepackage{listings}
\usepackage{fancyvrb}
\usepackage{fvextra}
\usepackage[utf8]{inputenc}
\usepackage[russian,english]{babel}

\usepackage[group-separator={,}]{siunitx}
\usepackage[inline,final]{showlabels}
\usepackage{enumitem}
\usepackage{physics} %

\def\Snospace~{\S{}}

\DeclareUnicodeCharacter{03C3}{$\sigma$}
\DeclareUnicodeCharacter{2264}{$\leq$}

\tikzstyle{every node}=[font=\small]
\setcitestyle{notesep={: }}

\newcommand{\sys}{Holt\xspace}

\fvset{breaklines=true}

\newif\ifdraft

\newcommand{\cc}[1]{\texorpdfstring{\mbox{\smaller[0.5]\texttt{\detokenize{#1}}}}{\texttt{\detokenize{#1}}}}

\theoremstyle{plain}
\newtheorem{theorem}{Theorem}

\NewDocumentCommand \hoareCV {O{c} m m m m}{
  {\begin{aligned}[#1]
  &\curlybracket{#2} \\
  &\quad{#3} \\
  &\curlybracket{#4} \\
  &\curlybracket{#5}
  \end{aligned}}%
}

\newcommand{\TLA}{$\text{TLA}^+$}



\input{code/fmt.tex}

\begin{document}

\title{Verifying Distributed Systems with Self-Checking Workloads}
\author{
  Upamanyu Sharma \quad
  Joseph Tassarotti$^\dag$ \quad
  M. Frans Kaashoek \quad
  Nickolai Zeldovich \\
  \em MIT CSAIL \qquad $^\dag$ New York University
}
\date{\vspace{-2\baselineskip}}

\maketitle

\begin{abstract}
Formal verification can establish the correctness of a distributed system across
all executions, including concurrency, crashes, and network failures.  While
modern LLMs can write formal proofs with little human effort, formulating the
right top-level theorems for complex systems remains challenging.  We propose
formulating correctness theorems for distributed systems using \emph{self-checking
workloads} (SCWs): executable programs that drive a system with client
operations and assert end-to-end correctness properties, such as
linearizability, on the results.  Unlike traditional formal specifications, SCWs
are as easy to write and understand as end-to-end tests, yet proving that an SCW
never fails guarantees correctness across \emph{all} concurrent interleavings,
crashes, and network failures.

\sys{} is our framework for using AI agents to automatically construct
machine-checked proofs of SCW safety for Go distributed systems.
Using \sys{}, we verified correctness properties for nine
open-source production and research systems, including linearizability of
\cc{etcd}'s production Raft library.
Proving these theorems required several code changes to the systems, some of
which have since been adopted by their developers.

\end{abstract}
\section{Introduction}
\label{sec:intro}

Formal verification is on the cusp of being practical for real-world distributed
systems. Distributed systems have long been a target of formal verification research,
because concurrency, crashes, and network failures give rise to an enormous number
of possible executions, making it easy for developers to overlook a tricky ordering
of events that leads to incorrect behavior.
Formal verification is attractive because it can prove that a system is correct across
\emph{all} executions.  But scaling verification to large codebases requires large
proofs, which have traditionally taken too much human effort to be practical.
Now, however, LLMs are capable of writing proofs autonomously, thus removing a
long-standing barrier to applying verification to real systems.

With LLMs reducing the cost of writing proofs, a key remaining challenge lies in
coming up with theorems to prove for a system. Prior verified distributed
systems prove theorems expressed in mathematical formalisms that are unfamiliar
to most developers, such as concurrent separation
logic~\cite{sharma:grove,krogh-jespersen:aneris,chang:psm} or \TLA{}~\cite{lamport:tla}. While LLMs
can assist in writing these theorem statements, auditing them after the fact
remains difficult, and there is a risk that the LLM has proven a theorem that
misses properties that a developer cares about.

To address this, recent work has suggested extracting theorem statements from a
codebase's existing tests.  For example, Anthropic and
Theorem~\cite{anthropic:formal-verification} recently took a large corpus of
fuzz tests from the OSS-Fuzz project and proved that the tested systems would
never crash and that no assert statements would be violated, for any possible
inputs that the fuzzer could generate.  This kind of theorem is simple to
understand and is expressed in terms that are familiar to developers.  However,
a limitation of this approach is that existing fuzz tests may exercise only a
small part of a system, and the properties checked by asserts are typically
simple, leaving out important aspects of correctness.

This paper argues that it is possible to scale up this approach to verify full
functional correctness of distributed systems by asking developers to write a
form of test that we call \emph{self-checking workloads} (SCWs).  An SCW is
written as a set of programs that run across multiple machines, execute a
workload that nondeterministically exercises a wide range of a system's
behaviors, and assert correctness properties about the resulting execution (the
``self-checking'' part).  For example, an SCW for the \cc{etcd} key-value store
might start the \cc{etcd} server implementation on a set of server machines, run
several client machines that issue random \textsc{put} and \textsc{get}
operations, and use an orchestrator machine to collect the history of operations
from all clients and assert that this history is linearizable using a checker
such as Porcupine~\cite{athalye:porcupine}. 

Once a developer has written an SCW, our new framework \sys allows them to 
prove that the SCW programs running on the machines never panic, for every possible
cluster configuration, thread interleaving,
choice of operations in the workload, and pattern of network partitions and
machine crashes.  SCW theorems are therefore powerful because they prove the
system's correctness for \emph{every} possible execution.
At the same time, SCWs are easy to formulate and understand because they are written as executable code
rather than sophisticated logical formulas. 
In fact, SCWs are often simpler to write than good integration tests because they do not require writing harnesses or test code
 that drives the system into specific concurrency configurations, network setups, or failure modes that are more likely to elicit bugs.
 Finally, SCWs can
capture properties that span the execution of the whole workload, such as
linearizability across requests, crash durability, or access control checks
(e.g., once permission is revoked, future requests should be denied).

\sys is a framework for stating and proving SCW theorems about systems written
in Go, and provides support for AI agents to write proofs, relying on the Lean
proof assistant~\cite{demoura:lean4} to ensure that proofs are correct without
requiring the developer to explicitly read or audit them.  \sys builds on the
Grove framework~\cite{sharma:grove} for proving distributed systems using
concurrent separation logic (CSL).  To help AI agents write proofs on top of
Grove, \sys provides a set of natural language hints about how agents should
construct CSL specs, invariants, and proofs for individual functions.

Using \sys{}, we verified large parts of \cc{etcd} ($\sim$32k lines of code proven
with $\sim$1M lines of proof and 138 axioms), culminating in theorems capturing
the correctness of the Raft library used by \cc{etcd}, the \cc{etcd} key-value
API, and the abstraction layer on top of \cc{etcd} used by Kubernetes.  In
addition to \cc{etcd}, we applied \sys{} to the HashiCorp Raft
library and seven research prototypes based on prior systems papers.
For each, we wrote SCWs to check linearizability and proved that the SCWs never fail, with
almost no developer involvement in the agent proof process.  The agents had to
fix several bugs in these systems, including \cc{etcd}, to prove the
theorems.

The contributions of this paper are:

\begin{CompactItemize}

\item An approach to formulating correctness theorems for distributed systems
  with self-checking workloads: SCW theorems state that an end-to-end assertion
  about the whole cluster's execution never fails, capturing sophisticated
  functional correctness properties such as linearizability, crash durability,
  watch ordering, and access control.

\item \sys, a framework for using AI agents to prove self-checking workloads
  for distributed systems in Go.

\item A case study of applying \sys to \cc{etcd}, HashiCorp Raft, and a variety of
  research prototypes of distributed systems, including an analysis of the
  code changes (e.g., bug fixes) that the agents made to prove the
  theorems, the performance impacts of these changes, and the effort
  required to re-prove a system after a change.

\end{CompactItemize}

All of \sys is publicly available including the verified \cc{etcd}
SCWs.
\footnote{The generic framework at the time of writing is at
\url{https://github.com/mit-pdos/perennial/tree/8386854bd9ee3a1b47b29c38dc12f0ce2d0ca55f}.
The case studies and AI skills are at
\url{https://github.com/mit-pdos/etcd-grove/tree/aef24f7ff976f340f0fbbc4686076a01edfabbad}.}
Using this public release, an independent research group applied \sys to their
protocol and shared their experience (see \autoref{sec:automatic}).

\sys's approach has several limitations.  SCW theorems cover only safety
properties, not liveness.  They also guarantee correctness only for the
operations, configurations, and properties exercised by the workload.
Finally, the guarantees are subject to the correctness of \sys's trusted
assumptions, including trusted semantics and specifications for unverified code
like the Go runtime, gRPC, and the network (\autoref{sec:framework:external}).

\section{The SCW approach}
\label{sec:theorem}

Our approach to verifying distributed systems is to write self-checking
workloads (SCWs) and prove that they never fail.  SCWs are programs that run the
distributed system, invoke operations against it, record responses, and check
system-level properties, such as linearizability, on the recorded trace. \sys
enables developers to state a theorem that guarantees that all executions of the
SCW have no top-level failures (no \cc{panic} in Go), covering the entire
distributed system (including concurrency, networking, and tolerated crashes).
Because the theorem quantifies over every choice the SCW and its environment can
make (the operations that clients issue, when they issue them, the scheduling of
threads, and the messages that the network loses, reorders, or retransmits), it
rules out bugs anywhere in the system implementation that such an execution
could expose.

\begin{figure}
\input{code/raft-api}
\vspace{-\baselineskip}
\caption{Raft's API (simplified).  The application drives \cc{Node} and
  implements \cc{Storage}, which Raft reads; the application writes the log
  through its own methods, here \cc{MemoryStorage}'s.}
\label{fig:raft-api}
\end{figure}

\subsection{Example SCW for Raft library}

SCWs enable developers to state correctness properties for complex
concurrent interfaces.  For example, consider the interface of the Raft
library in \cc{etcd}, as shown in \autoref{fig:raft-api}.  The API of
the Raft library is complex, because it leaves storage, networking,
and applying entries to the application, and expects the application to run a loop over \cc{Ready} batches.
Each batch holds new entries to persist, messages to send, committed
entries, and possibly a snapshot.  The application must persist the
entries before sending the messages, apply the committed entries, and
then call \cc{Advance}.  Meanwhile Raft keeps reading the same storage,
and the application may snapshot and compact the log at any time, as
long as it never discards an entry Raft still needs.

\begin{figure}
\input{code/kv-main}
\vspace{-\baselineskip}
\caption{An SCW for \cc{etcd}'s Raft library (simplified).  \cc{RunReplica} runs on
  each server machine, and \cc{Check} on the client machine.  \cc{Check} drives
  a cluster of any size with random configuration changes and leadership
  disruptions.}
\label{fig:kv-main}
\end{figure}

To state correctness properties for the Raft library, a developer can write an
SCW, such as the simplified example shown in \autoref{fig:kv-main}.  The SCW
implements a toy replicated key-value store called \cc{kvraft} on top of Raft's
interface.  The SCW implements replicas (the \cc{RunReplica} function, which
ultimately calls \cc{r.run()}) talking to each other over TCP, keeping durable
state in a file, and restarting from that file after a crash.  The key-value
store supports \textsc{put} and \textsc{get} operations through the Raft log,
configuration changes, and leadership transfers; it also takes snapshots of its
state and compacts its log.

The workload in this simplified example is just two operations, \cc{put()}
followed by a \cc{get()}, run concurrently with random reconfigurations.
The reconfigurations, as chosen by \cc{randomConfiguration()}, add or
remove nodes from the Raft cluster, or change the target replica
used by the \cc{put()} and \cc{get()} operations.  The self-checking
aspect of the workload lies in checking that the \cc{get()} returns the
value that was supplied to \cc{put()}, and calling \cc{panic()} if the
check fails.

\paragraph{SCW theorem.}

Once the developer writes an SCW, \sys helps them state a theorem about
the SCW, saying that the SCW never fails, which is a broad statement
about the complete execution, including both client-side code, running
as part of the \cc{Check()} function calling \cc{put} and \cc{get}, as
well as server-side code implementing the Raft protocol on the replicas.
For example, we prove the following SCW theorem for the example shown
in \autoref{fig:kv-main}:

\begin{theorem}[\textsc{Raft-SCW}]
\label{thm:kvraft}
For every cluster configuration (any number of replicas, their
addresses, data directories, the bootstrap voters, and Raft's options),
consider the deployment in which
\begin{itemize}[nosep,leftmargin=*]
\item each replica $i$ runs \cc{RunReplica} with index $i$ and the
  configuration's arguments, on a machine that may crash at any step and
  restart; and
\item one client machine, which never crashes, runs \cc{Check} with the
  configuration's arguments.
\end{itemize}
Then, in every execution of this deployment, no thread panics or runs
into undefined behavior.
\end{theorem}

This theorem implies that the \cc{get} always observes the result of
the \cc{put}, because \cc{Check} would otherwise panic.  This is a
strong theorem despite its simplicity, because it holds for all
possible executions, regardless of which configuration changes are randomly
chosen, which messages the network loses, how the network partitions, how
threads interleave, or which replicas crash.  By stating that
the SCW will not panic for \emph{any} such choices, the theorem implies
that the implementation of the Raft library must handle all of these
possible events in a way that does not violate the SCW's check.

An important benefit of the SCW theorem statement is that it is both
easy to understand (it is a statement about an SCW, a set of programs
like the tests developers already write and read, with no sophisticated
logical statements or complex invariants) and powerful (covering arbitrary
developer-chosen properties for all possible executions).  Moreover,
SCWs dovetail well with existing end-to-end tests that developers may
write; e.g., our checks for \cc{etcd} and Kubernetes build on the checks
in these systems' existing tests.  Unlike existing tests, however, the
developer of an SCW does not need to worry about how to force the test
code to execute any particular tricky interleaving, network failure, etc.

\paragraph{Linearizability SCW.}

The simple SCW shown in \autoref{fig:kv-main} checks just two
operations, and they execute sequentially rather than concurrently.
A developer can extend the SCW to capture the expected behavior
of the Raft library in the presence of many concurrent operations,
as shown in \autoref{fig:kv-porcupine}.  Here, the client function
spawns an arbitrary number of clients (\cc{nClients}), each of them
issuing a random number of operations (\cc{nOps}), with each operation
randomly being either a \textsc{put} or a \textsc{get} of a random key.
The SCW records the start and end times of each operation, along with the
result of the operation.  The top-level function then uses the Porcupine
checker~\cite{athalye:porcupine} to check whether the observed history
is linearizable, by invoking \cc{porcupine.CheckOperations()} and calling
\cc{panic()} if the check fails.

In this SCW, the clients are running in separate goroutines on the same
machine, but still communicate with the Raft cluster over the network.
In the full version of the SCW that we formulate and prove for the
\cc{etcd} Raft library, the clients each run on a separate machine,
and report the history to a single orchestrator machine, which performs
the Porcupine linearizability check.

\begin{figure}
\input{code/kv-porcupine}
\vspace{-\baselineskip}
\caption{A generalized \cc{Check} for \cc{kvraft} that issues random
  \cc{put} and \cc{get} operations from concurrent clients and uses
  Porcupine to check linearizability against a sequential key-value
  model (\cc{kvModel}).}
\label{fig:kv-porcupine}
\end{figure}

We prove a version of the \textsc{Raft-SCW} theorem for this
linearizability-checking SCW, stating that, in every execution of
the SCW in \autoref{fig:kv-porcupine}, no thread panics or runs into
undefined behavior.

\subsection{Theorem implications}

Proving the \textsc{Raft-SCW} theorem rules out a wide range of bugs in the
implementation, even though the SCW does not explicitly test for them.
Because the theorem guarantees that no execution can panic or trigger
undefined behavior---across all thread interleavings, network failures, and
crashes---it precludes Go runtime errors (both language-level panics and
explicit internal invariant checks), data races (which \sys{}'s Go
semantics treat as undefined behavior), interface
misuse and malformed messages (which violate callee or receiver
preconditions), and distributed-protocol or logic bugs that could cause the
end-to-end check to fail.

As a concrete example, proving the \textsc{Raft-SCW} theorem (\autoref{fig:kv-porcupine}) uncovered a
subtle linearizability bug in \cc{etcd}'s Raft library: when a configuration
change shrinks the cluster to a single voter and that node wins an election,
Raft's single-voter shortcut (\cc{IsSingleton}) answers \cc{ReadIndex}
(\autoref{fig:raft-api}) immediately from the new leader's commit index before
it has committed an entry in its own term.  Consequently, a client read can
return a stale index that misses an entry committed and acknowledged by the
previous leader.  We reported this bug and our fix was merged upstream into
\cc{etcd-io/raft}.
Other efforts to find bugs in \cc{etcd}'s Raft---including \cc{etcd}'s own
testing, Antithesis's protocol-level verification~\cite{padhye:antithesis-raft}, and our own experiments
asking LLMs to find bugs without carrying out proofs (\autoref{sec:related})---did not find this bug.

The key limitation of an SCW theorem is that it covers only its workload.
For example, if an SCW does not exercise some operations or configurations,
the theorem does not say anything about bugs in those settings.

\section{The \sys{} Framework}
\label{sec:framework}

\begin{figure}[t]
  \begin{center}
    \begin{tikzpicture}[
    font=\fontfamily{phv}\selectfont\scriptsize,
    box/.style={rectangle, rounded corners=2pt, thick, align=center,
      inner sep=2pt, font=\fontfamily{phv}\selectfont\scriptsize},
    gobox/.style={box, draw=blue!50!black, fill=blue!5, minimum height=0.8cm,
      minimum width=1.85cm, text width=1.75cm},
    tbox/.style={box, draw=teal!60!black, fill=teal!10},
    cell/.style={box, draw=teal!60!black, fill=teal!10, minimum height=0.55cm,
      minimum width=2.45cm, text width=2.35cm, inner sep=1pt},
    layer/.style={rectangle, draw=#1!50!black, thick, fill=#1!10,
      font=\fontfamily{phv}\selectfont\scriptsize, align=center,
      minimum height=0.5cm, minimum width=6.6cm, text width=6.4cm},
    arrow/.style={-{Latex[length=2mm]}, thick, draw=gray!70!black},
    lbl/.style={font=\fontfamily{phv}\selectfont\tiny, text=black!70, align=center},
  ]

  \node[gobox] (src) at (0.925,4.75)
    {Go source code\\[-1pt]{\tiny(etcd, Raft, bbolt)}};
  \node[gobox] (drv) at (3.3,4.75)
    {Go SCW\\[-1pt]{\tiny(runs as a test)}};
  \node[tbox, minimum height=0.8cm, minimum width=1.85cm, text width=1.75cm]
    (dlib) at (5.675,4.75)
    {SCW library\\[-1pt]{\tiny\S\ref{sec:framework}}};
  \draw[arrow] (dlib) -- node[lbl, above] {uses} (drv);

  \node[layer=teal, draw=teal!60!black] (thm) at (3.3,3.45)
    {\textbf{Theorem statement}: the SCW never panics};
  \draw[arrow] (src) -- node[lbl, right] {\sys translator} (src |- thm.north);
  \draw[arrow] (drv) -- node[lbl, right] {\sys translator} (drv |- thm.north);
  \node[layer=orange] (proof) at (3.3,2.85)
    {\textbf{Proof}: specs and proofs of the system's functions};

  \draw[thick, draw=teal!60!black, fill=teal!10] (0,1.6) rectangle (6.6,2.35);
  \node[font=\fontfamily{phv}\selectfont\scriptsize\bfseries] at (0.5,1.975) {\sys};
  \node[cell] at (2.45,1.975) {Execution model {\tiny\S\ref{sec:framework:exec}}};
  \node[cell] at (5.1,1.975) {Proof library {\tiny\S\ref{sec:framework:proving}}};

  \node[layer=gray] at (3.3,1.1)
    {\textbf{Grove}: Go semantics, distributed systems};
  \node[layer=gray] at (3.3,0.5)
    {\textbf{Iris}: concurrent separation logic, soundness};
  \node[layer=gray] at (3.3,-0.1)
    {\textbf{Lean} proof checker: checks all of the above};

  \node[box, draw=gray!50!black, fill=gray!10, minimum height=2.6cm,
    minimum width=1.4cm, text width=1.3cm, anchor=north] (agents) at (7.6,3.6) {};
  \node[box, draw=none, fill=none, text width=1.35cm, anchor=north, inner sep=4pt]
    at (agents.north) {AI agents\\[1pt]{\tiny write specs\\and proofs}};
  \node[cell, minimum width=1.25cm, text width=1.2cm, minimum height=0.8cm]
    at (7.6,1.75) {Agent\\skills {\tiny\S\ref{sec:framework:proving}}};
  \draw[arrow] (agents.west |- proof) -- (proof.east);
\end{tikzpicture}
  \end{center}
\vspace{-\baselineskip}
\caption{Overview of \sys.}
\label{fig:framework}
\end{figure}

To allow for stating and proving theorems like \textsc{Raft-SCW}
(\autoref{thm:kvraft}),  \sys{} formally defines the behavior of distributed
systems running real Go code and includes natural language hints to help AI
agents prove correctness for codebases that lack internal specifications.  \sys
(\autoref{fig:framework}) builds on Goose~\cite{chajed:goose-coqpl},
Perennial~\cite{chajed:perennial}, and Grove~\cite{sharma:grove} (implemented in
Lean~\cite{demoura:lean4} rather than Rocq), inheriting their distributed Go
execution model, their concurrent separation logic (CSL) libraries
and standard-library specs, and Iris's soundness theorem.  Over Grove, \sys
introduces an extensible Go-level operational semantics for real-world Go code,
and supports reference implementations for external, unverified libraries.

\subsection{SCW theorems for real Go distributed systems}
\label{sec:framework:exec}

\sys{} formally defines how real-world Go code executes by translating Go source
code into a formalized language with an operational semantics in Lean.  \sys{}
does this by extending Goose (which did not support real-world Go code) and its
operational semantics to handle complex interface operations, generics,
anonymous struct types with fields, \cc{range} over strings (decoding UTF-8
runes) and \cc{range}-over-func iterators, and \cc{panic}/\cc{recover}. \sys
does not include an operational semantics for reflection or general unsafe Go,
but defines enough \cc{unsafe} semantics for \cc{bbolt}, \cc{etcd}'s embedded
key-value database.

For distributed systems executions, \sys{} builds on Grove. The operational
semantics of a Go thread executing expression $e$ (e.g., a function call) on a
machine with state $m$ (e.g., its heap) in a system with global state $g$ (e.g.,
the network state) is given by a thread-local transition relation $(e, m, g)
\leadsto_t (e', m', g')$, defining all possible next states. The semantics also
has a crash transition $m \leadsto_c m'$, defining the possible states $m'$ of a
machine after a crash (e.g., empty heap, but same files). 
For each transition of the distributed system, the semantics nondeterministically selects
a machine and then either (1) picks a thread on that machine and takes a thread-local step according to
$\leadsto_t$, or (2) performs a crash transition $\leadsto_c$ on the machine.
By stating theorems
for SCWs under this operational semantics, proofs cover \emph{all} possible
concurrent interleavings and crashes of machines.

\subsection{Proving SCWs with external code}
\label{sec:framework:external}
Distributed systems often make use of external libraries for networking,
durability, marshalling, logging, data structures, etc. \sys{}'s operational
semantics for Go does not define the behavior of many of these external
libraries, because they may rely on unsupported Go features such as reflection or
unsafe, or they may be outside of Go, such as Linux file systems.

To support proving distributed systems built on top of such external libraries,
\sys{} provides three ways of formally defining the behavior of these unverified
external libraries, as shown in \autoref{fig:external-code}.

\begin{figure}[t]
  \begin{center}
    \begin{tikzpicture}[
  font=\footnotesize,
  panel/.style={draw, inner sep=5pt, text width=0.88\columnwidth,
                align=left},
  title/.style={font=\footnotesize\bfseries, anchor=south west,
                inner sep=1.5pt},
  file/.style={inner sep=0pt, anchor=north east,
               font=\scriptsize\ttfamily, text=gray!70!black},
  node distance=8mm,
]
\node[panel, font=\scriptsize\ttfamily] (ref) {%
  func runtime\_Semrelease(s *uint32, \_ bool, \_ int) \{\\
  \quad atomic.AddUint32(s, 1)\\
  \}};
\node[title] at ([yshift=1pt]ref.north west) {(a) Go reference implementation};

\node[panel, below=0.7 of ref.south] (ext) {%
  $\qty(\mathtt{conn.Read}(b), m, g) \leadsto (n, m', g') \;\triangleq\; \ldots$};
\node[title] at ([yshift=1pt]ext.north west) {(b) Operational semantics extensions};

\node[panel, below=0.7 of ext.south] (spec) {%
  \textbf{Axiom}\quad $\{\,\ldots\,\}\ \mathtt{(*gob.Encoder).Encode}(v)\ \{\,\ldots\,\}$};
\node[title] at ([yshift=1pt]spec.north west) {(c) Trusted CSL specifications};
\end{tikzpicture}
  \end{center}
\caption{\sys supports external, unverified code in three ways.}
\label{fig:external-code}
\end{figure}

\paragraph{Go reference implementations.}
Some libraries that cannot be verified with \sys{} can instead be reimplemented
with a reference implementation in Go, which can be verified. For instance, Go's
runtime semaphore implementation interacts with the internals of the Go
scheduler, which is not part of \sys{}'s semantics. As in
\autoref{fig:external-code}(a), a Go reference implementation for semaphores can
be built using only atomic operations on integers.  This reference
implementation has lower performance than Go's semaphores (because
\cc{Semacquire} spins), but its purpose is to serve as an alternate
implementation. This reference implementation can be verified, which allows for
proving code on top of it. One can audit reference models through differential
testing, to make sure that possible behaviors of the original code are also
possible in the reference implementation.  \sys{} currently provides reference
implementations for a number of libraries.  These implementations are 8,758
lines of Go code covering 61,889 lines of unverified Go code. 

\paragraph{Operational semantics extensions.}
\sys{} also supports compositional extensions to the operational semantics
(\autoref{fig:external-code}(b)) to define the behavior of external libraries.
Extensions add new state and transitions to \sys{}'s base operational semantics.
Multiple extensions can be combined together in defining the execution semantics
of a program.

For instance, \sys{} includes a network semantics for Go's \cc{net} library. The
state consists of in-flight bytes, and transitions allow for any in-flight bytes
to be received. This nondeterminism is how SCW theorems with networking cover
all possible network failures.

\sys{} also includes an extension for files on Linux, at the level of Go's
\cc{os} library. This extension's state consists of a directory tree with inodes
(so open files follow \cc{rename} and survive \cc{unlink}, which \cc{etcd}'s WAL
relies on), file descriptors, in-flight file operations, \cc{fsync}, file
locks, and read-only \cc{mmap} (for \cc{bbolt}). In addition to transitions
describing how these operations execute, the extension defines a crash transition
relation $\leadsto_c$, defining all the possible starting states of the file
system after a crash. For each byte, the file tracks all possible post-crash
values, including the last successful \cc{fsync}ed byte and every write since.
Since \sys's crash transitions may occur at any step, including during recovery from an earlier
crash, this allows SCW theorems for systems using files for crash recovery to cover all possible
ways that crashes might affect a file's contents.

\paragraph{Trusted CSL specifications.}
Finally, \sys{} allows for proofs to make use of trusted CSL specifications for
functions. These are Lean axioms for CSL specifications. For
instance, \sys{} uses trusted specifications for Go's \cc{gob} encoding library
in its proofs of distributed systems. These are challenging to audit
because they are written with CSL, and it is possible to state axioms with
contradictory pre/postconditions. \sys{} has trusted specifications for
marshalling libraries, gRPC, logging libraries, and functions in external
libraries that use Go features unsupported by \sys{}.

While using \sys{}, we start proving SCWs using trusted CSL specifications for
external libraries. Over time, we either verify the library implementation or
replace its specification with a reference implementation or operational
semantics. Initial axioms have often turned out to be false for subtle reasons,
but they let agents make progress, and fixing them has never exposed a bug in a
previously verified function.

\subsection{Proving SCW theorems with AI agents}
\label{sec:framework:proving}

Given an SCW such as \autoref{fig:kv-porcupine}, \sys provides a generic
top-level theorem stating that no thread panics or runs into undefined
behavior. AI agents then generate the intermediate specs and proofs.  Because
Lean checks every proof, developers need only audit the SCW and
any new extensions or axioms they add.  CSL makes this tractable for
agents: rather than reasoning directly about global thread interleavings,
network failures, and crashes, an agent proves one function at a time
sequentially using \sys's ghost-state libraries and Go standard-library specs,
and CSL's soundness theorem lifts those per-function proofs to the global SCW
theorem.

\paragraph{Agent skills for unannotated codebases.}
A key challenge in verifying existing systems is that CSL
requires a spec for every function and an invariant for every piece of shared
state, yet codebases like \cc{etcd}'s Raft library
(\autoref{fig:raft-api}) have no internal specifications.  \sys provides a
``skill'' file that guides agents through a staged workflow: first, write specs
only for cross-package interfaces and shared invariants, leaving their proofs
unfinished; second, have a fresh agent review each spec against the code and
its callers (and optionally write Go tests to sanity-check interface behavior)
while the first agent fixes any issues; finally, prove packages in parallel,
one agent per package, writing internal function specs on the fly since a wrong
internal spec affects only proofs within its package and is caught and fixed
quickly.

\section{Verifying \cc{etcd} with \sys}
\label{sec:verif}

\begin{figure}
\centering
\begin{tikzpicture}[
    font=\fontfamily{phv}\selectfont\scriptsize,
    box/.style={rectangle, rounded corners=2pt, thick, align=center,
      font=\fontfamily{phv}\selectfont\scriptsize, inner sep=2pt,
      minimum height=0.6cm},
    k8s/.style={box, draw=blue!50!black, fill=blue!5},
    client/.style={box, draw=teal!60!black, fill=teal!8},
    etcd/.style={box, draw=orange!60!black, fill=orange!8},
    raft/.style={box, draw=violet!60!black, fill=violet!8},
    store/.style={box, draw=green!40!black, fill=green!8},
    group/.style={rectangle, rounded corners=3pt, draw=#1, thick, fill=white},
    title/.style={font=\fontfamily{phv}\selectfont\scriptsize\bfseries,
      anchor=north west, inner sep=0pt},
    arrow/.style={-{Latex[length=1.6mm]}, thick, draw=gray!70!black},
    biarrow/.style={{Latex[length=1.6mm]}-{Latex[length=1.6mm]}, thick,
      draw=gray!70!black},
    lbl/.style={font=\fontfamily{phv}\selectfont\tiny, text=black!70,
      align=center},
  ]

  \draw[group=blue!50!black] (2.9,6.88) rectangle (8.4,8.08);
  \node[title] at (3.02,7.96) {Kubernetes API server};
  \node[k8s, minimum width=2.3cm, text width=2.2cm, minimum height=0.58cm]
    (kcompactor) at (4.2,7.31) {compactor};
  \node[k8s, minimum width=2.3cm, text width=2.2cm, minimum height=0.58cm]
    (etcdthree) at (7.05,7.31) {\texttt{etcd3} storage};

  \draw[group=teal!60!black] (0,5.18) rectangle (8.4,6.53);
  \node[title] at (0.12,6.41) {\texttt{etcd} client library {\normalfont(\texttt{clientv3})}};
  \node[client, minimum width=2.3cm, text width=2.2cm, minimum height=0.65cm]
    (ecache) at (1.35,5.65) {cache\\[-2pt]{\tiny watch cache}};
  \node[client, minimum width=2.3cm, text width=2.2cm, minimum height=0.65cm]
    (kv) at (4.2,5.65) {KV, Watch,\\[-2pt]Lease, Auth};
  \node[client, minimum width=2.3cm, text width=2.2cm, minimum height=0.65cm]
    (kclient) at (7.05,5.65) {kubernetes\\[-2pt]{\tiny for Kubernetes}};

  \draw[arrow] (kcompactor.south) -- (kv.north);
  \draw[arrow] (etcdthree.south) -- (kclient.north);
  \draw[arrow] (ecache) -- (kv);
  \draw[arrow] (kclient) -- (kv);

  \draw[group=orange!60!black, fill=orange!3] (0.3,0.2) rectangle (8.4,4.7);
  \draw[group=orange!60!black, fill=orange!3] (0.15,0.1) rectangle (8.25,4.6);
  \draw[group=orange!60!black] (0,0) rectangle (8.1,4.5);
  \node[title] at (0.12,4.38) {\texttt{etcd} member (one of 3)};

  \node[etcd, minimum width=4.6cm, text width=4.5cm, minimum height=0.75cm]
    (grpc) at (2.5,3.6) {gRPC handlers\\[-2pt]{\tiny KV, Watch, Lease, Auth}};
  \node[raft, minimum width=2.6cm, text width=2.5cm, minimum height=0.75cm]
    (raftlib) at (6.6,3.6) {Raft library\\[-2pt]{\tiny log, elections, ReadIndex}};
  \draw[arrow] (kv.south) -- (4.2,0 |- grpc.north);
  \node[lbl, right] at (4.22,4.94) {gRPC};
  \draw[biarrow] (raftlib.east) -- (8.4,3.6);
  \node[lbl, anchor=south east] at (8.0,4.02) {to/from other members};

  \node[etcd, minimum width=7.8cm, text width=7.7cm, minimum height=0.7cm]
    (server) at (4.05,2.5)
    {\texttt{etcd} server\\[-1pt]{\tiny propose requests; apply committed entries}};
  \draw[arrow] (grpc.south) -- (grpc.south |- server.north);
  \draw[arrow] (6.15,0 |- server.north) -- node[lbl, left] {Propose, Advance} (6.15,0 |- raftlib.south);
  \draw[arrow] (7.15,0 |- raftlib.south) -- node[lbl, right] {\texttt{Ready}} (7.15,0 |- server.north);

  \node[store, minimum width=1.5cm, text width=1.4cm] (wal) at (0.9,1.4)
    {WAL,\\[-2pt]snapshots};
  \node[store, minimum width=2.5cm, text width=2.4cm] (mvcc) at (3.05,1.4)
    {MVCC store\\[-2pt]{\tiny revisions, key index, watches}};
  \node[store, minimum width=1.65cm, text width=1.55cm] (lessor) at (5.275,1.4)
    {lessor\\[-2pt]{\tiny lease expiry}};
  \node[store, minimum width=1.7cm, text width=1.6cm] (auth) at (7.1,1.4)
    {auth store\\[-2pt]{\tiny users, roles}};
  \node[store, minimum width=6.15cm, text width=6.05cm] (bbolt) at (4.875,0.45)
    {bbolt {\tiny(B+ tree in one file)}};
  \draw[arrow] (wal.north |- server.south) -- node[lbl, left] {log} (wal.north);
  \draw[arrow] (mvcc.north |- server.south) -- node[lbl, right] {apply} (mvcc.north);
  \foreach \n in {lessor, auth} {
    \draw[arrow] (\n.north |- server.south) -- (\n.north);
    \draw[arrow] (\n.south) -- (\n.south |- bbolt.north);
  }
  \draw[arrow] (mvcc.south) -- (mvcc.south |- bbolt.north);
\end{tikzpicture}
\caption{The major components of \cc{etcd}.}
\label{fig:etcd}
\end{figure}
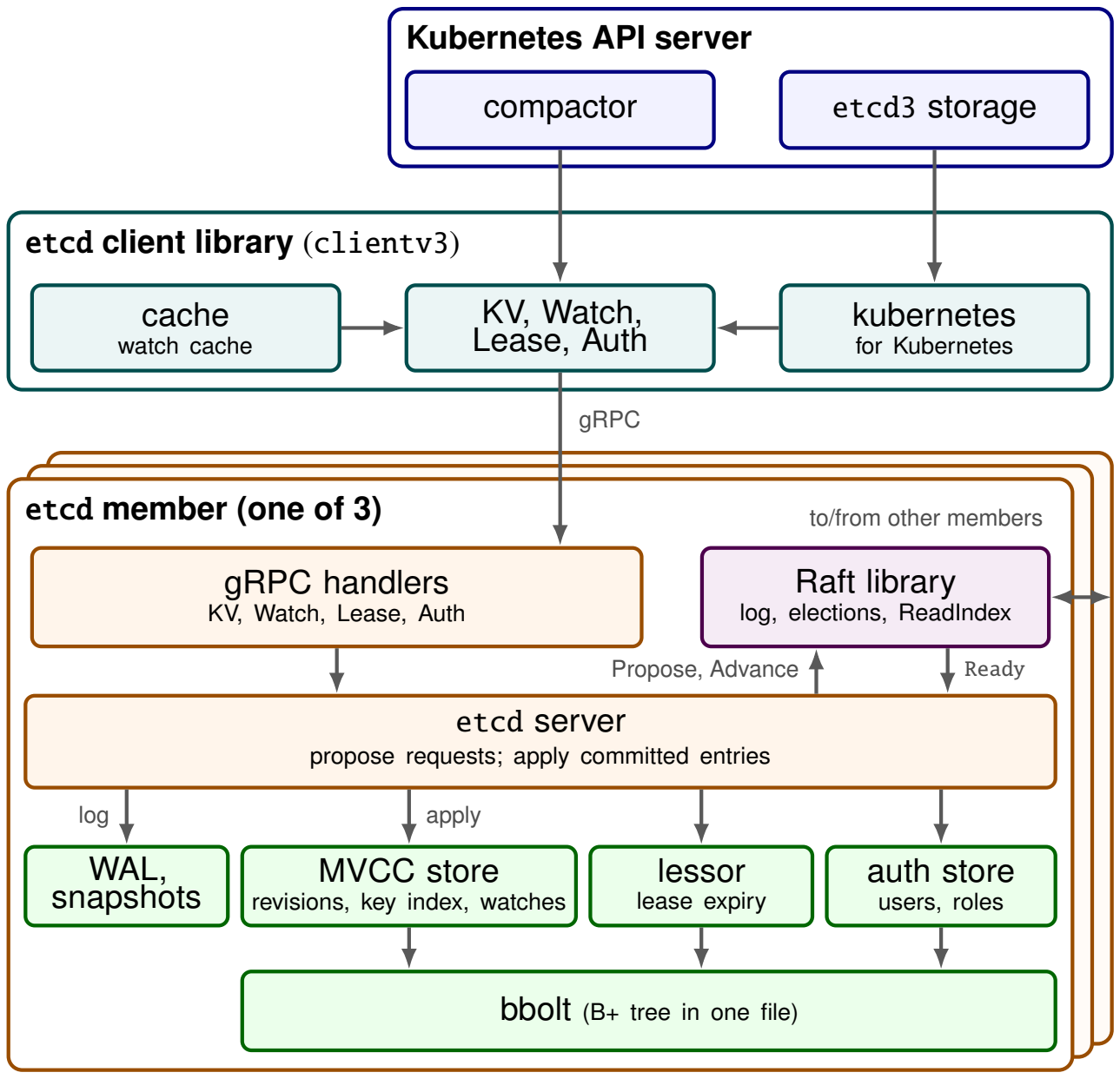

\cc{etcd} is an open-source
distributed key-value store analogous to Chubby~\cite{burrows:chubby}
and ZooKeeper~\cite{hunt:zookeeper}.  We picked it as a challenging
target because it is a large, complex, widely used distributed system
whose correctness matters.  As shown in \autoref{fig:etcd}, \cc{etcd} is
implemented as a replicated state machine using Raft~\cite{ongaro:raft}
and provides a multi-version key-value store with transactions and watches.

\cc{etcd} is critical infrastructure: standard Kubernetes clusters,
including the managed Kubernetes services of several major cloud providers,
store all of their state in \cc{etcd}.  Every Kubernetes object, from
pods to secrets, is a key in \cc{etcd}; controllers learn about changes
through watches that the Kubernetes API server relays from \cc{etcd},
and update objects with transactions conditioned on \cc{etcd} revisions.
A stale read or a missed watch event can cause a controller to act on
outdated state or not act at all, and a lost write silently discards a
change to the cluster.

The \cc{etcd} developers take correctness seriously.  They document precise
guarantees for each API~\cite{etcd:api_guarantees}, they maintain a suite
of robustness tests that run \cc{etcd} clusters under injected failures and
check the resulting histories for linearizability~\cite{etcd:robustness};
\cc{etcd} has also been analyzed by Jepsen~\cite{kingsbury:jepsen-etcd}.
Nonetheless, serious bugs continue to surface, such as data
inconsistency between members~\cite{etcd:issue13766}, stale
reads~\cite{etcd:issue20418}, and watches that deliver old
events~\cite{etcd:issue20221}: testing explores only some executions, and
the bugs that remain occur in rare interleavings of failures, concurrent
requests, and background tasks.  By covering every execution, formal
verification can eliminate all bugs covered by the SCW theorems.

\begin{figure*}
\centering
\footnotesize
\setlength{\tabcolsep}{2.5pt}

\begin{tabular}{@{}llrrrr@{}}
\toprule
\textbf{System component} & \textbf{SCW: cluster, workload, and checked property} & \textbf{SCW lines of Go} & \textbf{Verified lines of Go} & \textbf{Lines of proof} & \textbf{Axioms} \\
\midrule
k8s storage & Kubernetes' storage layer and compactor on \cc{etcd}, no crashes & 3,567+1,513 & 32,007 & 956,913 & 138 \\
\midrule
etcd & members that do not crash, clients, and network faults & 3,726+811 & 31,056 & 956,633 & 127 \\
\quad key-value & linearizable operations & 1,282+811 &  &  &  \\
\quad watch & watches and the watch cache deliver exactly the writes, in order & 502 &  &  &  \\
\quad lease & lease reads, catch-up, and expiry & 166 &  &  &  \\
\quad auth & forbidden requests are refused and reveal nothing & 505 &  &  &  \\
\midrule
raft & crashing kv replicas; proposals, reads, and reconfiguration & 346+79 & 7,741 & 225,671 & 0 \\
\midrule
mvcc store & 2 members' stores under every store operation & 1,426 & 12,583 & 353,388 & 24 \\
\midrule
raft \TLA{} tracing & Raft nodes' traces conform to \cc{etcd}'s \TLA{} model of Raft & 353+2,109 & 7,460 & 235,184 & 0 \\
\midrule
raft Antithesis tracing & crashing Raft nodes' traces conform to Antithesis's model & 1,618+2,277 & 7,733 & 266,436 & 0 \\
\midrule
wal & \cc{etcd}'s WAL on a crashing node, checked against a reference model & 720+349 & 6,147 & 172,119 & 6 \\
\bottomrule
\end{tabular}

\caption{
  The SCW theorems for \cc{etcd}, with the lines of Go used to state each
  SCW, the lines of Go code proven for each SCW's theorem, and the lines of
  Lean proof.
  For SCW, $X$+$Y$ indicates an SCW with a Porcupine, \TLA{}, or reference model, where $X$
  is the lines of code for the SCW, together with $Y$ lines of model.
  \textbf{Verified lines of Go} counts the lines of Go code invoked by the SCW,
  including the SCW itself as well as the existing code from \cc{etcd}, Raft,
  bbolt, Kubernetes, third-party libraries, and the Go standard library itself.
  \textbf{Axioms} counts the number of trusted CSL specifications.
}
\label{fig:theorems}
\end{figure*}

\subsection{Theorems}

We proved several SCW theorems for \cc{etcd} and its components, as
listed in \autoref{fig:theorems}.  These SCWs cover the core \cc{etcd}
API~\cite{etcd:api_guarantees}, comprising key-value operations, watches,
leases, and authorization, and include the operations exercised by
\cc{etcd}'s and Kubernetes' own robustness tests.  The SCWs are not
limited to checking linearizability; they also check authorization,
crash recovery, and protocol conformance.  Although the SCWs
are stated in a small number of lines of code, their proofs cover a much
larger amount of code.

All proofs of these SCW theorems were written by AI agents (Claude Code).
The verification effort took about 87 days, including improvements to
\sys{} along the way.  We directed the agents, made design decisions
for complex APIs (such as the Raft library), and reviewed the SCWs.

\paragraph{Kubernetes \cc{etcd3} storage.}
The Kubernetes storage SCW is inspired by the library's existing robustness test
\cc{TestCorrectness}. Whereas \cc{TestCorrectness} is a single-process
integration test, our SCW runs multiple \cc{etcd} members, each with its Raft
node, apply loop, multi-version store, storage backend, and gRPC server, and
runs Kubernetes clients that build on \cc{etcd}'s client library.
The clients nondeterministically invoke operations to create, read, update,
and delete objects using the Kubernetes API, covering the same kinds of
operations covered by the original \cc{TestCorrectness}. The SCW also runs
concurrent compactors, which are threads that run on each Kubernetes API server
and coordinate to periodically compact \cc{etcd}'s multi-version state.  The SCW
checks for linearizability of reads and writes using a Porcupine model of
the storage API, and it checks that compaction does not cause any reads at the
latest revision to fail due to a ``compacted'' error.

Executions of this SCW cover all possible concurrent interleavings and network
behavior, including a buggy execution that agents discovered in which two
snapshots sent from a leader to a follower in quick succession cause the
follower to panic. \cc{etcd} handles snapshots with two concurrent threads. One
thread interacts with the Raft library and clears out old snapshot files when it
learns of a new snapshot. The second thread loads new snapshot files into
memory. When two snapshots are delivered to a follower by the network in quick
succession, it is possible that the first thread handles both snapshots before the
second thread is interleaved. In this case, the first thread deletes the file
for the first snapshot because it sees a newer snapshot. The second thread
attempts to read it and panics because the file is no longer on disk.

Note that the SCW itself is not focused on \cc{etcd} snapshots: the SCW simply
starts servers and invokes client operations using Kubernetes' API. But because the
implementation uses snapshots and theorems about SCWs cover \emph{all}
possible interleavings and network behavior irrespective of their likelihood,
this buggy execution is ruled out by a proof of the SCW (after applying a fix
for this bug in the implementation).
The ability to rule out bugs across large implementations is what makes
SCW theorems powerful.

\paragraph{\cc{etcd}.}
While the Kubernetes SCW implicitly covers parts of \cc{etcd}, it only
uses a limited subset of the core \cc{etcd} API.  To gain better
coverage of other \cc{etcd} features, we implemented a more general SCW
for \cc{etcd}.  This SCW runs multiple server and client machines that
do not crash, and exercises key-value operations, watches, leases,
and authorization.

To exercise the key-value API, the \cc{etcd} SCW invokes random KV
operations, including gets, range reads, puts, deletes, and transactions
with multiple keys and multiple kinds of comparisons.  An orchestrator
machine collects the requests and responses across multiple client
machines, which each pick random operations to invoke on the servers.
After the clients are all done running a sequence of random operations,
the orchestrator program uses Porcupine to check for linearizability of
the \cc{etcd} request-response trace.  This Porcupine check relies on a
Porcupine model that tracks each key's value, version, and modification
revision, along with the store's revision, and allows a write that returned
an error to take effect later, at most once, or never.  By performing
the linearizability checks from the client's perspective, this SCW also
exercises the client-side cache library, which uses \cc{etcd}'s watch
mechanism for updating the cache.

Covering the cache library with the SCW is useful for two reasons: it
checks that the \cc{cache} itself is correctly implemented and it also
implicitly checks that \cc{etcd} handles watches correctly.  Proving this
SCW helped find a bug in which a server sent a progress notification to
a newly created watch before sending the actual events that occurred
earlier. This occurs when there are two watches sharing a single gRPC
stream. For each stream, the server uses one Go channel as a queue for
creation responses and another channel as a queue for KV events, all of
which are waiting to be sent to the client. If a new watch is created
while a progress notification is already queued in the event channel,
it is possible for that watch's creation response to be sent first. The
client then expects that any future progress notification would also
cover this new watch.  However, the progress notification was enqueued
\emph{before} the new watch even existed, and thus does not guarantee
anything about the new watch.  When it arrives, the client concludes
that the new watch is up-to-date, despite missing events.

In addition to linearizability, the SCW also checks \cc{etcd}'s
authorization mechanism.  The SCW sets up users and permissions with
authorization disabled, then enables it.  Several clients act as attackers
(one sends no token, and one sends a forged token), and several other
clients act as honest users.  The clients issue random key-value
operations, both inside the protected key range and outside of it.
The SCW checks that every request prohibited by the permissions fails,
and that every reply contains only keys allowed to be read.

The authorization check in the SCW also caught bugs.  For example, when
a client calls \cc{LeaseTimeToLive}, the server returns the lease's
remaining time-to-live and, optionally, the names of the keys attached
to the lease.  Since a lease can hold keys put by different users, the
server first checks that the caller may read every key attached to the
lease in its local lease table.  It then looks up the lease again (on a
follower, in the leader's table) and returns whatever keys it finds
then.  If another user attaches a key to the lease in between, or the
follower has not yet applied that put, \cc{LeaseTimeToLive} returns the
name of a key the caller may not read.  The SCW asserts that no reply
reveals such a key, so proving it required a fix that checks the keys
actually returned.

\paragraph{Raft.}
The \cc{etcd} SCW does not invoke \cc{etcd} cluster membership changes and
does not exercise crash recovery.  To check these features,
we developed an SCW specifically for Raft, by developing a simple
key-value application built on top of Raft, along the lines of
\autoref{fig:kv-porcupine}. This SCW helped find and fix bugs related
to membership changes as discussed in \autoref{sec:theorem}.

\paragraph{Raft \TLA{} trace validator.}
While the Raft SCW covers end-to-end correctness, it does not ensure that the
implementation actually follows the Raft protocol.  Deviations from Raft could,
for instance, cause liveness problems, which we do not verify. 
The \cc{etcd} Raft developers instrumented their Go implementation to emit traces
and used TLC~\cite{yu:tlc} to validate those traces against a \TLA{} model of
Raft. We developed an additional SCW to check protocol conformance with
a Go trace checker based on the \TLA{} model.

The SCW proof did not uncover new bugs in Raft's protocol logic, but it did
uncover several issues in the \TLA{} model itself.  For instance, some
of the stated \TLA{} invariants were incorrect.  One such invariant
(\cc{LeaderCompletenessInv}) checked for Raft's leader completeness
property by checking that if entry $e$ is committed on some server,
and if some server $\ell$ is a leader in a term higher than $e$'s term,
then $\ell$'s log contains $e$. This property is actually false of the Raft
protocol. For instance, an entry from term $1$ can be committed for the
first time by term $3$'s leader while the term $2$ leader, which has
not heard about term $3$, lacks the entry.  The invariant incorrectly
required the term $2$ leader to contain the entry.

\paragraph{Raft Antithesis \TLA{} trace validator and durability.}
We also developed and proved an SCW for another \TLA{} model and trace checker
for Raft developed by Antithesis~\cite{padhye:antithesis-raft}.  Our Raft SCW
found three bugs in the Raft library that were not reported by Antithesis.

However, the Antithesis checker found a bug in the Raft library that
our SCW did not find.  This bug required persisting Raft log entries and
crashing before persisting an update to the Raft commit index. Our SCW
for Raft only persisted entries and the commit index together, so it was
possible to prove the SCW without fixing this particular bug.  In fact,
while developing the SCW and working on the proofs, our AI agents flagged
the potential problem.  We incorrectly believed that the Raft library
required its users to persist the entries and commit index atomically,
so we decided to prove an SCW that persisted durable state all at once.
Once we saw the Antithesis bug, we realized that Raft actually intended to
support fine-grained durability, like in the Antithesis test.  We improved
our SCW to persist state at a finer granularity, writing protocol state
and entries one at a time.

\paragraph{\cc{wal}.}
\cc{etcd} uses a write-ahead logging library (\cc{wal}) to durably store
Raft protocol state including client operations, so servers can recover
from crashes.  We wrote a specialized SCW to prove that the write-ahead
log is crash-safe, which provides an easy-to-audit correctness property for
\cc{wal}.

The SCW for \cc{wal} runs on a single machine that can crash and
restart at any time. To check that \cc{wal} correctly persists data,
the SCW uses a separate history file to durably record all started
\cc{wal} operations and a bound on those that \cc{wal} acknowledged
as persisted. This separate history file is written by the SCW using
simple whole-file writes (using \cc{rename()} to achieve atomicity). This
allows the SCW to check that after a crash and restart, \cc{wal} has not
lost state that was acknowledged to a client and that \cc{wal}
does not contain operations that were never requested by the client.

This SCW helped find subtle crash behaviors of \cc{wal}, such as a bug that
caused stale log entries to reappear in the Raft log after crash recovery.
When leadership changes in Raft, old log entries sometimes conflict with
new entries or snapshots from the new leader and are discarded. \cc{wal}'s
recovery procedure normally discards these entries correctly, but if
the conflict happened at or below the index of a snapshot, \cc{wal}
incorrectly kept entries that should have been deleted.

\paragraph{Gaining confidence in Porcupine.}
Many of the \cc{etcd} SCWs use Porcupine to check for linearizability.
Porcupine implements a tricky backtracking search with memoization. To gain
confidence that Porcupine correctly checks linearizability, we proved a theorem
that Porcupine succeeds if and only if its recorded history is linearizable with
respect to the model.

\subsection{Code changes to prove theorems}
\label{sec:verif:bugs}
\label{sec:bugs:apply}

To prove the SCW theorems, our agents made a number of changes to the
\cc{etcd} implementation, as shown in \autoref{fig:etcd-changes}.  Some of
these were necessary for \sys to translate the code without changing
its behavior: naming embedded fields and type aliases in \cc{etcd}'s
client and cache, and, in \cc{bbolt}, replacing \cc{uintptr} arithmetic with
\cc{unsafe.Add} and \cc{unsafe.Slice}.  Other changes were necessary
to fix bugs, which would have otherwise made the theorems unprovable.
Some of these fix bugs that an agent reproduced with a failing Go test;
the others fix defects not reproduced by a Go test, most often in recovery
from a crash (e.g., a missing \cc{fsync} of a directory after creating
a file in it) or on an error path that panicked.  Finally, some changes
fix bugs that agents found in the course of verification, but which did
not require fixing in order to prove the correctness theorems. These
included liveness bugs, bugs in behavior that the specification allows
either way, and bugs in code or situations that the theorems do not cover.

\begin{figure}
\centering
\footnotesize
\begin{tabular}{@{}p{1.55in}rrr@{}}
\toprule
\textbf{Change} & \textbf{etcd} & \textbf{Raft} & \textbf{bbolt} \\
\midrule
\multicolumn{4}{@{}l}{\textit{Bug fixes to satisfy the proof}} \\
\quad with a failing Go test               & 18 & 3  & 1  \\
\quad no failing Go test: crash recovery   & 10 & -- & -- \\
\quad no failing Go test: other            & 11 & -- & -- \\
\midrule
\multicolumn{4}{@{}l}{\textit{Bug fixes not necessary for the theorem}} \\
\quad with a failing Go test               &  2 & -- & 3  \\
\quad no failing Go test: crash recovery   &  5 & -- & 1  \\
\quad no failing Go test: other            &  5 & 1  & 2  \\
\midrule
For translation; same behavior            &  8 & -- & 5  \\
\midrule
Total                                     & 59 & 4  & 12 \\
\bottomrule
\end{tabular}
\caption{Changes in our verified forks of \cc{etcd}, Raft, and \cc{bbolt}.}
\label{fig:etcd-changes}
\end{figure}

A number of these bugs have been fixed in the upstream version of \cc{etcd}
after we reported them and suggested verified fixes.  Other bugs were
not significant enough for developers to fix yet (and some of them we
assumed the developers would not be interested in fixing, and did not even
report, based on our prior interactions with the developers), such as a
panic from overflow caused by $2^{31}$ concurrent watches.

\section{Verifying other distributed systems}
\label{sec:automatic}

To demonstrate the broad applicability of \sys beyond \cc{etcd}, and the effort
required to apply it, we also verified the HashiCorp Raft library, as well as
seven existing research prototypes of systems papers, as shown in
\autoref{fig:automatic}. CRAQ and VR are third-party implementations, and the
rest are the papers' own artifacts (EPaxos is a corrected version from the
SwiftPaxos artifact).  Another research group independently applied \sys to
their georeplicated transaction system, shown as Anonymous in the table, since
it is under submission.

\begin{figure*}
\centering
\footnotesize
\setlength{\tabcolsep}{2.5pt}

\begin{tabular}{@{}ll rrrr rr@{}}
\toprule
\textbf{System} & \textbf{Protocol} & \textbf{SCW lines of Go} & \textbf{Verified lines of Go} & \textbf{Lines of proof} & \textbf{Axioms} & \textbf{Hours} & \textbf{Tokens} \\
\midrule
\cc{hashicorp/raft}~\cite{ongaro:raft,hashicorp:raft-code} & Raft, used by Consul, Nomad, and Vault & 626 & 9,323 & 139,545 & 1 & - & - \\
\midrule
CRAQ~\cite{terrace:craq,preston:go-craq-code} & chain replication with reads at every node & 557 & 4,770 & 90,070 & 6 & 3.4 & 1.0B \\
VR~\cite{liskov:vr-revisited,srivastava:go-vsr-code} & primary-backup with view changes & 523 & 3,256 & 69,348 & 0 & 3.5 & 1.4B \\
Rabia~\cite{pan:rabia,pan:rabia-code} & randomized leaderless agreement & 547 & 4,873 & 74,029 & 13 & 6.0 & 2.3B \\
EPaxos~\cite{moraru:epaxos,ryabinin:swiftpaxos-code} & leaderless consensus with recovery & 260+223 & 6,021 & 146,882 & 3 & 7.8 & 3.2B \\
QuePaxa~\cite{tennage:quepaxa,tennage:quepaxa-code} & consensus without timeouts on the critical path & 509+210 & 6,540 & 107,262 & 28 & 4.0 & 2.2B \\
Gryff~\cite{burke:gryff,burke:gryff-code} & ABD registers with RMWs via EPaxos & 356+172 & 7,191 & 160,178 & 4 & 8.4 & 4.5B \\
SwiftPaxos~\cite{ryabinin:swiftpaxos,ryabinin:swiftpaxos-code} & fast path for non-conflicting commands & 610 & 10,426 & 182,598 & 12 & 24.5 & 6.5B \\
Anonymous & georeplicated transactions & 872 & 7,520 & 175,051 & 0 & - & - \\
\bottomrule
\end{tabular}

\caption{SCW theorems proved for other distributed systems; notation is
  the same as in \autoref{fig:theorems}.  The last two columns show the
  time and tokens required to prove the SCW using Claude Code with Opus 5.5.}
\label{fig:automatic}
\end{figure*}

\paragraph{HashiCorp Raft.}
The HashiCorp Raft library is used in production systems. Its SCW runs
six servers, five clients, and an orchestrator that issues random membership
changes, leadership transfers, and snapshots, and checks the clients' writes and
reads with Porcupine. We prove that it never fails with servers that can crash
at any time and recover from files.

The proofs required 19 changes to the library, each with a Go test that
fails.  For example, a candidate counts votes against the configuration
it had before its pre-vote, so two leaders can be elected in the same
term; and \cc{persistVote} writes a vote's term and candidate separately,
so after a crash between the two writes a server can vote twice in one
term, letting a stale candidate overwrite a committed entry.

\paragraph{Research prototypes.}

To evaluate the effort required to apply \sys to prove SCW theorems, we picked
papers that propose distributed-system protocols and have public Go
implementations.  These papers cover tricky protocols and optimizations:
leaderless consensus with recovery (EPaxos), fast paths for non-conflicting
commands (SwiftPaxos), randomized agreement (Rabia), consensus without timeouts
on the critical path (QuePaxa), and reads at every node of a replication chain
(CRAQ).  None of their implementations were written to be verified.

We wrote one SCW template, 319 lines of Go, in the style of
\autoref{fig:kv-porcupine}, that is generic across all of these systems,
since they all have a similar client API.  For each specific system, we
then wrote a short adapter that connects the generic SCW to the specific
system's API.

For each system's SCW, we ran an agent with the task of proving the
SCW theorem.  The agent was isolated in a container to ensure that it
could not look at other proofs, such as \cc{etcd} or the other research
prototypes.  We analyzed the code changes proposed by the agents,
and applied the fixes to our copy of each system's code, as shown in
\autoref{fig:automatic-bugs}.  We then ran the agents a second time,
giving them access to the fixed code, but none of the other results of the
previous agents (such as their previous proofs).  \autoref{fig:automatic}
reports the number of hours it took this second agent to write the SCW
proof from scratch and the number of tokens it used.

\begin{figure}
\centering
\footnotesize
\begin{tabular}[t]{@{}l rr@{}}
\toprule
\textbf{System} & \textbf{Bugs} & \textbf{Fixes} \\
\midrule
CRAQ & 9 & 21\\
VR & 13 & 21\\
Rabia & 8 & 15\\
EPaxos & 15 & 31\\
\bottomrule
\end{tabular}%
\qquad
\begin{tabular}[t]{@{}l rr@{}}
\toprule
\textbf{System} & \textbf{Bugs} & \textbf{Fixes} \\
\midrule
QuePaxa & 9 & 11\\
Gryff & 14 & 29\\
SwiftPaxos & 24 & 42\\
Anonymous & - & 19 \\
\bottomrule
\end{tabular}
\caption{Number of fixes to the research prototype implementations
  (changes to code to make the SCW provable), and number of bugs found
  that could be triggered from the top-level client API.}
\label{fig:automatic-bugs}
\end{figure}

In addition to these seven research prototypes, another unrelated research
group proved an SCW for a georeplicated transaction system using \sys,
without our help.  Those researchers had no prior experience with
verification, but were able to write a detailed SCW and prove it using
\sys, finding subtle bugs in their recovery protocol in the process.

\paragraph{Verifying \cc{etcd} pull requests.}

To evaluate the effort required to adapt the proofs over time, we took
all 366 pull requests open against \cc{etcd} on one day, and for each
one ran an agent tasked with proving the \cc{etcd} SCW theorem for the
PR's code, without changing the theorem.

\begin{figure}
\centering
\footnotesize
\begin{tabular}{@{}lrr@{}}
\toprule
\textbf{Outcome} & \textbf{PRs} & \textbf{Median time} \\
\midrule
No verified code changed             & 211 & -- \\
Re-proved, no proof changes          &  40 & 13 min \\
Re-proved                            &  89 & 48 min \\
Re-proved with new axioms            &  14 & 86 min \\
Found a bug or a broken axiom        &  10 & -- \\
Required \sys{} framework change  &   2 & -- \\
\bottomrule
\end{tabular}
\caption{Re-proving the \cc{etcd} SCW theorem for 366 open \cc{etcd} pull requests.}
\label{fig:prs}
\end{figure}

\autoref{fig:prs} shows the results.  Most PRs changed no code that the
theorem covers, such as documentation or tooling changes, or experimental
packages not covered by the SCW.
Of the remaining 155, the agent re-proved the theorem for 143,
most within an hour; the largest, which threads request IDs through the
server's request path, took 8 hours.  For 6 PRs, the proof attempt
instead exposed a problem: five had bugs, which the agent confirmed
with a failing Go test, and one did not compile.  For another 4 PRs,
the agent gave up because the PR changed an assumption of one of our
axioms (for example, turning on Raft's asynchronous storage writes by
default, which our axiom assumes does not happen).
The remaining two PRs both added a \cc{sync.Map} field to
\cc{rafthttp.Transport}, whose underlying \cc{internal/sync.HashTrieMap}
type was not supported by \sys's Go library.

\section{Performance of verified systems}
\label{sec:eval}

Proving the distributed systems case studies required us to make many changes to
the implementations as we found issues. To avoid making changes that disable
important optimizations (e.g., by using locks that eliminate useful
concurrency), we evaluated the performance before and after our changes for
systems that include benchmarks. In some cases, the initial fixes we proved
resulted in lower performance, but we were able to use AI agents to quickly
re-prove an alternate fix maintaining more of the original system's performance.

\subsection{Verified \cc{etcd} performance}
\label{sec:eval:etcd}

\begin{figure}
\centering
\footnotesize
\setlength{\tabcolsep}{4pt}
\begin{tabular}{@{}ll rr rr@{}}
\toprule
& & \multicolumn{2}{c}{\textbf{In memory}} & \multicolumn{2}{c}{\textbf{EBS}} \\
\cmidrule(lr){3-4} \cmidrule(lr){5-6}
\textbf{Workload} & \textbf{Clients} & \textbf{Tput} & \textbf{p99} & \textbf{Tput} & \textbf{p99} \\
\midrule
put, sequential keys       & 1    & 1.01 & 1.01 & 1.00 & 1.01 \\
put, random keys           & 1    & 0.98 & 1.02 & 1.00 & 1.01 \\
put, sequential keys       & 1000 & 0.98 & 1.01 & 0.99 & 1.02 \\
put, random keys           & 1000 & 1.01 & 1.01 & 1.00 & 1.01 \\
txn-put                    & 1    & 0.97 & 1.02 & 0.99 & 1.00 \\
txn-put                    & 1000 & 0.96 & 1.04 & 0.98 & 1.01 \\
\midrule
linearizable read          & 1    & 0.99 & 1.02 & 1.00 & 1.03 \\
serializable read          & 1    & 0.99 & 0.99 & 0.99 & 1.00 \\
linearizable read          & 1000 & 1.01 & 0.99 & 0.99 & 1.03 \\
serializable read          & 1000 & 0.99 & 1.00 & 1.00 & 1.01 \\
\midrule
watch (event latency)      & 1    & ---   & 1.02 & ---   & 1.06 \\
\bottomrule
\end{tabular}

\caption{Verified \cc{etcd} relative to upstream (verified/upstream): throughput
  (higher is better) and 99th-percentile latency (lower is better), with each
  member's data in memory (tmpfs) or on EBS. Medians of 5 runs.
  1000 clients share 100 connections. The watch benchmark issues puts at a fixed
  rate, so its throughput is not meaningful; its latency is from a put to the
  event's delivery to every watcher.}
\label{fig:etcd-perf}
\end{figure}

We compare upstream \cc{etcd} against \cc{etcd} built from the code we verified,
using \cc{etcd}'s benchmark tool with the workloads of its performance
guide~\cite{etcd:performance}: puts, transactional puts, reads, and watches.
Experiments run either 1 client or 1000 clients over 100 connections, and all
use 8-byte keys and 256-byte values.  Three members run on one 16-core machine,
each pinned to 3 cores, with the benchmark on the other 7. Each member's data is
either in memory (tmpfs), which removes the cost of \cc{fsync} and so exposes
the CPU cost of the fixes, or on an EBS volume shared by the members.  

\autoref{fig:etcd-perf} shows the ratio of performance of our fixed version
against upstream \cc{etcd}. Throughput of our code was within 5\% of
upstream in every configuration (0.96 for transactional puts with 1000 clients
in memory).  The benchmark's client is upstream, so our fixes to the client
library are not measured.

\subsection{Performance of automatic verified artifacts}
\label{sec:eval:automatic}

\begin{figure*}
\centering
\footnotesize
\setlength{\tabcolsep}{4pt}
\begin{tabular}{@{}l r ll ll l r@{}}
\toprule
& & \multicolumn{2}{c}{\textbf{First proof}} & \multicolumn{2}{c}{\textbf{Final proof}} & & \\
\cmidrule(lr){3-4} \cmidrule(lr){5-6}
\textbf{System} & \textbf{Configs} & \textbf{Worst} & \textbf{Others} & \textbf{Worst} & \textbf{Others} & \textbf{Costly fix} & \textbf{Re-proof} \\
\midrule
Rabia      & 11 & 0.60 & 0.61--1.91 & 1.03 & 1.11--20.4 & locked poll of a slot's decision & 45 min \\
EPaxos     & 24 & 0.39 & 0.86--1.00 & 0.76 & 0.89--1.01 & executor holds replica lock per scan & 56 min \\
SwiftPaxos & 12 & 0.61 & 0.93--1.01 & 0.70 & 0.96--1.04 & accept in dependency order & 76 min \\
QuePaxa    & 6  & 0.99 & 1.00--1.00 & ---  & ---        & --- & --- \\
Gryff      & 8  & 0.97 & 0.98--1.00 & ---  & ---        & --- & --- \\
\bottomrule
\end{tabular}
\caption{Throughput of verified systems relative to the released versions.}
\label{fig:perf}
\end{figure*}

We measure the five research systems whose artifacts include a benchmark,
comparing the released code with the verified code. All processes run on one
16-core machine (servers on 10 cores, clients on 6); wide-area network
benchmarks use a simulated uniform round-trip delay.

\autoref{fig:perf} shows the results. QuePaxa and Gryff lose at most 3\%.  For
each of the other three systems, we measured the cost of fixes likely to cause
performance problems. We then designed and benchmarked a faster alternative for the
costliest fix and had an agent re-prove it.

For both EPaxos and Rabia, the fixes we improved use a lock to avoid a data
race. For Rabia, our fix has a server thread repeatedly acquire a slot's lock to
poll for its outcome, causing contention; the improved fix uses Go channels to
wait for an outcome to be set. This final fix results in better performance than
the upstream code because it does not waste CPU busy-waiting. For EPaxos, our fix has
executors hold the replica lock for the whole scan of a dependency graph; the
improved fix releases the lock after scanning each root, allowing other threads
to process messages in between.

When there are few conflicts, the rest of our verified EPaxos's cost comes from larger
fast quorums than the original EPaxos. EPaxos's recovery does not correctly
handle its smaller fast quorum sizes, so our verified version uses a fast
quorum size of 4 rather than 3 out of 5. EPaxos*~\cite{ryabinin:epaxos-star} fixes
EPaxos's recovery in a way that permits the smaller fast quorum, though we did
not verify EPaxos*.

Finally, for SwiftPaxos, our original fix requires followers to delay accepting
a command until all its dependencies are accepted or committed. Interestingly,
the original code has a TODO comment to check this property and a note that it
``seems to be satisfied already''. In our improved fix, when a follower accepts
a command, it immediately checks the commands waiting for it rather than handing
off the check to a separate thread; it also avoids sending redundant messages
when commands have to wait.

\section{Related work}
\label{sec:related}

This paper argues for using self-checking workloads (SCWs) as the basis for
stating correctness theorems for distributed systems and proving that the checks
in SCWs always succeed.  SCWs are similar to tests that have shown up in various
prior work on bug finding; our primary contribution lies in showing that it is
possible to prove theorems about end-to-end SCWs for realistic distributed
systems.

\paragraph{Reference models as specs.}
Amazon's ShardStore~\cite{bornholt:s3} uses reference models written in
Rust as specifications for ``lightweight formal methods'', and checks
that ShardStore's concurrent executions are linearizable with respect to
its reference model, similar to how SCWs use Porcupine~\cite{athalye:porcupine}
to check for linearizability.  For S3 Express One Zone, Amazon validated the
sequential behavior of the S3 API against a reference model using
model-based testing~\cite{jaber:s3models}.  The main difference is that
this paper's SCW theorems prove that the SCW never fails for \emph{all}
possible interleavings, whereas the prior work on S3 checks the
executions that are explored during testing and model checking.

\paragraph{Distributed testing and model checking.}
\cc{etcd}'s own robustness test suite~\cite{etcd:robustness}---along
with Jepsen~\cite{kingsbury:jepsen-etcd}---runs randomized client
workloads against a cluster under injected crashes and network
partitions and checks the resulting histories for linearizability using
checkers such as Porcupine.  \cc{etcd}'s robustness tests were an
inspiration for SCWs: an SCW takes the same kind of end-to-end
self-checking workload, but instead of testing only sampled runs, \sys
proves that the workload never fails for \emph{all} possible executions.

In general, distributed systems testing
frameworks that run SCWs~\cite{zhou:foundationdb,desai:modp,deligiannis:coyote}, model
checkers~\cite{yang:modist,killian:macemc,leesatapornwongsa:samc,tang:sandtable,hackett:pgo},
and runtime trace validators~\cite{howard:scv,ding:ellsberg} explore some system
executions; \sys{} proves correctness across all executions.

\paragraph{Test oracles.}
An SCW requires some form of check to determine whether an observed behavior was correct.
The problem of deciding if an output is correct is known more generally as the \emph{test oracle problem} in software testing~\cite{barr2015oracle}.
One can write this kind of check by hand~\cite{memarian2025pkvm}, but for some properties, this may be challenging.
One approach to address this is differential testing~\cite{mckeeman1998differential}, which compares results across implementations or configurations.
Another approach is metamorphic testing~\cite{chen1998metamorphic}, where the system is run twice, first on some input and then on a transformed version of that input whose output should relate to the first's in a known way.
These have been extensively applied to fuzz testing of compilers and databases, whose outputs are hard to check~\cite{yang2011csmith,slutz1998rags,rigger2020tlp, rigger2020norec, jiang2024eet,fu2026distsql}.
These techniques also apply to SCWs.

\paragraph{Tests as theorems.}
There is substantial prior work that connects executable tests to
theorem statements.  Parameterized unit tests~\cite{tillmann:put} treat
a test with inputs as a specification that holds for all inputs, and
symbolic execution checks a test harness's assertions over all
inputs~\cite{cadar:klee}.  At AWS, engineers have written test-like proof
harnesses that a model checker checks for all inputs, up to a
bound~\cite{chong:cbmc, delmas:kani}.  In proof assistants, the
properties that property-based tests check are themselves theorem
statements~\cite{paraskevopoulou:fpbt}, and recent work turns real-world
property-based tests into Lean theorems~\cite{dougherty:fvspec} and
fuzz tests into proofs that the code never crashes~\cite{anthropic:formal-verification}.
Other work uses one executable specification both to test and to
verify an implementation, such as a networked key-value
server~\cite{koh:itreeserver} and the Cedar authorization
language~\cite{disselkoen:cedar}. 
This paper extends this approach to distributed systems, where SCWs
capture global properties such as linearizability and access control.

\paragraph{Most general clients.}
One of the challenges in specifying and verifying libraries is that they are not
complete programs that run in isolation, and so their correctness depends upon
interactions with clients.
To account for this, it is common to combine the library with a client to
obtain a program that can be run end-to-end and then apply a verification technique to
this combined program~\cite{BurckhardtDMT10,Lowe17}.
However, a particular client may not exercise all aspects of a library.
To address this, one can instead use a \emph{most general client}~\cite{RinetzkyPRSY07,AmitRRSY07,DongolD15}
or \emph{most general environment}~\cite{ColbyGJ98},
which nondeterministically invokes a sequence of operations of the library.
In some cases, this most general client is a theoretical idea used in proving theorems
about a verification technique~\cite{GotsmanY13,LiangHFS13,BouajjaniEEH13}; in other cases
it is an explicitly constructed program used in the verification of a library~\cite{AmitRRSY07,Vafeiadis10}.

Like a most general client, a good SCW should try to cover the full range of a system's possible uses.
\sys's execution model and theorems cover all possible orderings of concurrent operations, network failures, and crashes, so a developer just needs to focus on ensuring that their SCW adequately invokes the range of operations of the system.

\paragraph{Distributed system verification.}
There has been substantial prior work on verifying distributed systems
at the protocol level, including work by Amazon on using \TLA{} for verifying protocols~\cite{newcombe:aws-formal}. 
A limitation of protocol-level verification is that there can be gaps between the model of the protocol and an implementation.
Recent work has sought to use agents to automate the process of developing protocol specifications and refining them against code implementations.
For example, AWS Project C2~\cite{aws:c2} uses an iterative approach to update an agent's specification as it finds mismatches with an implementation.
Antithesis verified
a \TLA{} model of \cc{etcd}'s Raft and used simulation testing to iteratively compare the model to traces produced by Raft~\cite{padhye:antithesis-raft}. 
Specula~\cite{specula:arxiv26} applied an agentic iterative loop to develop \TLA{} models for a wide range of systems.
While these approaches build confidence in protocol designs and can uncover deep bugs in implementations, they
do not formally prove the implementation correct.  For example, verifying
\cc{etcd}'s Raft implementation found several subtle bugs missed
by both Specula and Antithesis.

Prior work on formal verification of distributed and storage system
implementations has
focused on verifying clean-slate code written with verification in mind,
typically as part of the verification project~\cite{sharma:grove,
chang:psm, hawblitzel:ironfleet, wilcox:verdi, woos:verdi-raft,
lesani:chapar, chang:vmvcc, chajed:daisynfs,
hance:veribetrkv, chen:fscq, leblanc:power, rahli:velisarios, qiu:lido,
mcmillan:ivy, taube:ivy-modularity}.  Many of these projects are, of
course, motivated by real-world systems, but tend to encapsulate the
core verification challenges in a clean-slate implementation, such as the
work on verifying Kubernetes controllers~\cite{sun:anvil}. 
 A key difference in this paper is that we verify existing distributed systems, which were not written
for verification, and which therefore do not come with the intermediate
specs and abstractions that a system co-designed with its proof has.
Pereira et al.~\cite{pereira:verified-scion}
faced a similar challenge in verifying the SCION router. Working before AI agents, they report
roughly 2.7 person-years to annotate and verify the existing Go implementation
with Gobra~\cite{wolf:gobra} and an estimated 2--3 person-years to develop and verify protocol models
in Isabelle/HOL.

\paragraph{Agentic verification.}
There has been substantial recent work in using agents to help write
formal proofs (and formal specifications)~\cite{google:libsignal,
kaashoek:machcsl, yang:autoverus, anthropic:formal-verification}.  Although agents can
write proofs that are validated by proof checkers such as Lean and Rocq,
it is important to have confidence in the top-level theorem statement.
SCWs address this by providing short, easy-to-understand top-level theorems.  Much like prior work, we also
demonstrate that agents are highly effective at writing proofs, including
being able to prove many research distributed systems with zero developer
input (\autoref{sec:automatic}).

\paragraph{Agentic bug finding.}
One approach to finding bugs in distributed systems is to simply ask
an LLM agent to find bugs. Broadly speaking, bug finding is effective
at finding bugs without having to precisely formulate a specification,
but gives no guarantee whether more bugs remain.  Formal verification, such
as proving an SCW, guarantees that no more bugs remain within the scope of
the theorem.

To gain a quantitative sense for this, we took the bug fixes that
were necessary to satisfy our SCW theorems for \cc{etcd}, EPaxos, and
SwiftPaxos---39, 15, and 24 bugs respectively---and for each of the bugs,
we ran a Claude Code (Opus 5.5) agent tasked with finding bugs in the
specific function where we fixed that bug.  Claude found a median of 24,
9, and 12 bugs in these systems respectively.  Claude never found 5 bugs
in EPaxos and 11 bugs in SwiftPaxos, largely in the two systems' recovery
(8) and in SwiftPaxos's reuse of pooled descriptors (5), where the proofs
used a protocol invariant or an ownership argument.  For \cc{etcd}, the
agents had the most trouble with bugs involving concurrency
and asynchronous storage.  More powerful models or higher effort levels
can find more bugs, but a key difference with formal verification is
knowing when to stop looking for bugs in a particular scope.

\section{Conclusion}
\label{sec:conclusion}

Self-checking workloads (SCWs) let developers state end-to-end
correctness properties for distributed systems as executable tests,
and \sys enables developers to prove that their SCWs never panic for all
possible executions, including thread interleavings, network partitions,
and machine crashes.  We formulated and proved SCWs for two widely used
and extensively tested production systems, \cc{etcd} and the HashiCorp Raft
library, finding and fixing dozens of bugs.  AI agents can handle virtually
all of the proof effort: they
proved SCWs for seven research prototypes (3,000 to 10,500
lines of Go each) in 3 to 25 hours, with almost no developer input.

\section*{Acknowledgments}

We thank the \cc{etcd} developers, especially Marek Siarkowicz, for discussing
the bugs we reported, reviewing our fixes, and maintaining a code base and test
suite that made this work possible. We also thank members of the MIT PDOS group
for feedback that improved this paper. This work was supported by NSF awards
2318722, 2319167, 2319168, and 2524668.

\bibliography{n-str,paper,n,n-conf}{}

\begin{thebibliography}{98}
\providecommand{\natexlab}[1]{#1}
\providecommand{\url}[1]{\texttt{#1}}
\expandafter\ifx\csname urlstyle\endcsname\relax
  \providecommand{\doi}[1]{doi: #1}\else
  \providecommand{\doi}{doi: \begingroup \urlstyle{rm}\Url}\fi

\bibitem[Amit et~al.(2007)Amit, Rinetzky, Reps, Sagiv, and Yahav]{AmitRRSY07}
Daphna Amit, Noam Rinetzky, Thomas~W. Reps, Mooly Sagiv, and Eran Yahav.
\newblock Comparison under abstraction for verifying linearizability.
\newblock In Werner Damm and Holger Hermanns, editors, \emph{Computer Aided
  Verification: 19th International Conference ({CAV})}, volume 4590 of
  \emph{Lecture Notes in Computer Science}, pages 477--490. Springer, 2007.
\newblock \doi{10.1007/978-3-540-73368-3_49}.

\bibitem[Athalye(2017)]{athalye:porcupine}
Anish Athalye.
\newblock Porcupine: A fast linearizability checker written in {Go}.
\newblock \url{https://github.com/anishathalye/porcupine}, 2017.

\bibitem[Barr et~al.(2015)Barr, Harman, McMinn, Shahbaz, and
  Yoo]{barr2015oracle}
Earl~T. Barr, Mark Harman, Phil McMinn, Muzammil Shahbaz, and Shin Yoo.
\newblock The oracle problem in software testing: A survey.
\newblock \emph{IEEE Transactions on Software Engineering}, 41\penalty0
  (5):\penalty0 507--525, 2015.
\newblock \doi{10.1109/TSE.2014.2372785}.

\bibitem[Bornholt et~al.(2021)Bornholt, Joshi, Astrauskas, Cully, Kragl,
  Markle, Sauri, Schleit, Slatton, Tasiran, Geffen, and Warfield]{bornholt:s3}
James Bornholt, Rajeev Joshi, Vytautas Astrauskas, Brendan Cully, Bernhard
  Kragl, Seth Markle, Kyle Sauri, Drew Schleit, Grant Slatton, Serdar Tasiran,
  Jacob~Van Geffen, and Andrew Warfield.
\newblock Using lightweight formal methods to validate a key-value storage node
  in {Amazon} {S3}.
\newblock In \emph{Proceedings of the 28th ACM Symposium on Operating Systems
  Principles~(SOSP)}, Virtual conference, October 2021.

\bibitem[Bouajjani et~al.(2013)Bouajjani, Emmi, Enea, and
  Hamza]{BouajjaniEEH13}
Ahmed Bouajjani, Michael Emmi, Constantin Enea, and Jad Hamza.
\newblock Verifying concurrent programs against sequential specifications.
\newblock In \emph{Programming Languages and Systems: 22nd European Symposium
  on Programming ({ESOP})}, volume 7792 of \emph{Lecture Notes in Computer
  Science}, pages 290--309. Springer, 2013.
\newblock \doi{10.1007/978-3-642-37036-6_17}.

\bibitem[Brooker and Kong(2026)]{aws:c2}
Marc Brooker and Soonho Kong.
\newblock {Project C2}: New {AWS} technique spots the rare bugs the most
  advanced models miss.
\newblock
  \url{https://www.aboutamazon.com/news/aws/aws-project-c2-finds-bugs-ai-models-miss},
  November 2026.

\bibitem[Burckhardt et~al.(2010)Burckhardt, Dern, Musuvathi, and
  Tan]{BurckhardtDMT10}
Sebastian Burckhardt, Chris Dern, Madanlal Musuvathi, and Roy Tan.
\newblock {Line-Up}: A complete and automatic linearizability checker.
\newblock In \emph{Proceedings of the 31st {ACM} {SIGPLAN} Conference on
  Programming Language Design and Implementation ({PLDI})}, pages 330--340.
  {ACM}, 2010.
\newblock \doi{10.1145/1806596.1806634}.

\bibitem[Burke(2020)]{burke:gryff-code}
Matthew Burke.
\newblock {Gryff}.
\newblock \url{https://github.com/matthelb/gryff/tree/faea8bf494c4}, 2020.

\bibitem[Burke et~al.(2020)Burke, Cheng, and Lloyd]{burke:gryff}
Matthew Burke, Audrey Cheng, and Wyatt Lloyd.
\newblock Gryff: Unifying consensus and shared registers.
\newblock In \emph{Proceedings of the 17th USENIX Symposium on Networked
  Systems Design and Implementation~(NSDI)}, Santa Clara, CA, February 2020.

\bibitem[Burrows(2006)]{burrows:chubby}
Mike Burrows.
\newblock The {Chubby} lock service for loosely-coupled distributed systems.
\newblock In \emph{Proceedings of the 7th USENIX Symposium on Operating Systems
  Design and Implementation~(OSDI)}, Seattle, WA, November 2006.

\bibitem[Cadar et~al.(2008)Cadar, Dunbar, and Engler]{cadar:klee}
Cristian Cadar, Daniel Dunbar, and Dawson Engler.
\newblock {KLEE}: Unassisted and automatic generation of high-coverage tests
  for complex systems programs.
\newblock In \emph{Proceedings of the 8th USENIX Symposium on Operating Systems
  Design and Implementation~(OSDI)}, pages 209--224, San Diego, CA, December
  2008.

\bibitem[Chajed et~al.(2019)Chajed, Tassarotti, Kaashoek, and
  Zeldovich]{chajed:perennial}
Tej Chajed, Joseph Tassarotti, M.~Frans Kaashoek, and Nickolai Zeldovich.
\newblock Verifying concurrent, crash-safe systems with {Perennial}.
\newblock In \emph{Proceedings of the 27th ACM Symposium on Operating Systems
  Principles~(SOSP)}, pages 243--258, Huntsville, Ontario, Canada, October
  2019.

\bibitem[Chajed et~al.(2020)Chajed, Tassarotti, Kaashoek, and
  Zeldovich]{chajed:goose-coqpl}
Tej Chajed, Joseph Tassarotti, M.~Frans Kaashoek, and Nickolai Zeldovich.
\newblock Verifying concurrent {Go} code in {Coq} with {Goose}.
\newblock In \emph{Proceedings of the 6th International Workshop on Coq for
  Programming Languages~(CoqPL)}, New Orleans, LA, January 2020.

\bibitem[Chajed et~al.(2022)Chajed, Tassarotti, Theng, Kaashoek, and
  Zeldovich]{chajed:daisynfs}
Tej Chajed, Joseph Tassarotti, Mark Theng, M.~Frans Kaashoek, and Nickolai
  Zeldovich.
\newblock Verifying the {DaisyNFS} concurrent and crash-safe file system with
  sequential reasoning.
\newblock In \emph{Proceedings of the 16th USENIX Symposium on Operating
  Systems Design and Implementation~(OSDI)}, pages 447--463, Carlsbad, CA, July
  2022.

\bibitem[Chang et~al.(2023)Chang, Jung, Sharma, Tassarotti, Kaashoek, and
  Zeldovich]{chang:vmvcc}
Yun-Sheng Chang, Ralf Jung, Upamanyu Sharma, Joseph Tassarotti, M.~Frans
  Kaashoek, and Nickolai Zeldovich.
\newblock Verifying {vMVCC}, a high-performance transaction library using
  multi-version concurrency control.
\newblock In \emph{Proceedings of the 17th USENIX Symposium on Operating
  Systems Design and Implementation~(OSDI)}, Boston, MA, July 2023.

\bibitem[Chang et~al.(2026)Chang, Tassarotti, Kaashoek, and
  Zeldovich]{chang:psm}
Yun-Sheng Chang, Joseph Tassarotti, M.~Frans Kaashoek, and Nickolai Zeldovich.
\newblock Verifying a high-performance distributed transaction system using
  permissioned state machines.
\newblock In \emph{Proceedings of the 32nd ACM Symposium on Operating Systems
  Principles~(SOSP)}, Prague, Czechia, September--October 2026.

\bibitem[Chen et~al.(2015)Chen, Ziegler, Chajed, Chlipala, Kaashoek, and
  Zeldovich]{chen:fscq}
Haogang Chen, Daniel Ziegler, Tej Chajed, Adam Chlipala, M.~Frans Kaashoek, and
  Nickolai Zeldovich.
\newblock Using {Crash Hoare Logic} for certifying the {FSCQ} file system.
\newblock In \emph{Proceedings of the 25th ACM Symposium on Operating Systems
  Principles~(SOSP)}, pages 18--37, Monterey, CA, October 2015.

\bibitem[Chen et~al.(1998)Chen, Cheung, and Yiu]{chen1998metamorphic}
Tsong~Yueh Chen, Shing-Chi Cheung, and Siu-Ming Yiu.
\newblock Metamorphic testing: A new approach for generating next test cases.
\newblock Technical Report HKUST-CS98-01, Department of Computer Science, Hong
  Kong University of Science and Technology, 1998.

\bibitem[Cheng et~al.(2026)Cheng, Pial, Tang, Su, Ma, Hackett, Beschastnikh,
  Huang, and Xu]{specula:arxiv26}
Qian Cheng, Saad Mohammad~Rafid Pial, Ruize Tang, Yiming Su, Emilie Ma, Finn
  Hackett, Ivan Beschastnikh, Yu~Huang, and Tianyin Xu.
\newblock Specula: Scaling formal specifications for autonomous model checking
  of system code.
\newblock arXiv:2607.25333, 2026.
\newblock URL \url{https://arxiv.org/abs/2607.25333}.

\bibitem[Chong et~al.(2020)Chong, Cook, Kallas, Khazem, Monteiro,
  Schwartz-Narbonne, Tasiran, Tautschnig, and Tuttle]{chong:cbmc}
Nathan Chong, Byron Cook, Konstantinos Kallas, Kareem Khazem, Felipe~R.
  Monteiro, Daniel Schwartz-Narbonne, Serdar Tasiran, Michael Tautschnig, and
  Mark~R. Tuttle.
\newblock Code-level model checking in the software development workflow.
\newblock In \emph{Proceedings of the 42nd International Conference on Software
  Engineering: Software Engineering in Practice~(ICSE-SEIP)}, pages 11--20,
  Virtual conference, July 2020.

\bibitem[Colby et~al.(1998)Colby, Godefroid, and Jagadeesan]{ColbyGJ98}
Christopher Colby, Patrice Godefroid, and Lalita~Jategaonkar Jagadeesan.
\newblock Automatically closing open reactive programs.
\newblock In \emph{Proceedings of the {ACM} {SIGPLAN} 1998 Conference on
  Programming Language Design and Implementation ({PLDI})}, pages 345--357.
  {ACM}, 1998.
\newblock \doi{10.1145/277650.277754}.

\bibitem[de~Moura and Ullrich(2021)]{demoura:lean4}
Leonardo de~Moura and Sebastian Ullrich.
\newblock The {Lean 4} theorem prover and programming language.
\newblock In \emph{Proceedings of the 28th International Conference on
  Automated Deduction~(CADE)}, pages 625--635, Virtual conference, July 2021.

\bibitem[{Decentralized and Distributed Systems Research Lab at
  EPFL}(2026)]{tennage:quepaxa-code}
{Decentralized and Distributed Systems Research Lab at EPFL}.
\newblock {QuePaxa}.
\newblock \url{https://github.com/dedis/quepaxa/tree/bd16e25ad089}, 2026.

\bibitem[Deligiannis et~al.(2021)Deligiannis, Ganapathy, Lal, and
  Qadeer]{deligiannis:coyote}
Pantazis Deligiannis, Narayanan Ganapathy, Akash Lal, and Shaz Qadeer.
\newblock Building reliable cloud services using {Coyote} actors.
\newblock In \emph{Proceedings of the 12th ACM Symposium on Cloud
  Computing~(SOCC)}, pages 108--121, Seattle, WA, November 2021.

\bibitem[Delmas et~al.(2026)Delmas, Hassan, Hu, Kumar, Monteiro, Nguyen,
  Palacios, Val, Tautschnig, Adam, Schwartz-Narbonne, and Zech]{delmas:kani}
R{\'e}mi Delmas, Zyad Hassan, Qinheping Hu, Rahul Kumar, Felipe~R. Monteiro,
  Thanh Nguyen, Adri{\'a}n Palacios, Celina Val, Michael Tautschnig, Justus
  Adam, Daniel Schwartz-Narbonne, and Carolyn Zech.
\newblock Kani: A model checker for {Rust}.
\newblock In \emph{Proceedings of the 41st IEEE/ACM International Conference on
  Automated Software Engineering~(ASE)}, pages 4091--4103, Munich, Germany,
  October 2026.

\bibitem[Desai et~al.(2018)Desai, Phanishayee, Qadeer, and Seshia]{desai:modp}
Ankush Desai, Amar Phanishayee, Shaz Qadeer, and Sanjit~A. Seshia.
\newblock Compositional programming and testing of dynamic distributed systems.
\newblock In \emph{Proceedings of the 33rd Annual ACM Conference on
  Object-Oriented Programming, Systems, Languages, and Applications~(OOPSLA)},
  pages 159:1--159:30, Boston, MA, November 2018.

\bibitem[Ding et~al.(2025)Ding, Wang, Li, and Panda]{ding:ellsberg}
Ding Ding, Zhanghan Wang, Jinyang Li, and Aurojit Panda.
\newblock Runtime protocol refinement checking for distributed protocol
  implementations.
\newblock In \emph{Proceedings of the 22nd USENIX Symposium on Networked
  Systems Design and Implementation~(NSDI)}, pages 1305--1326, Philadelphia,
  PA, April 2025.

\bibitem[Disselkoen et~al.(2024)Disselkoen, Eline, He, Headley, Hicks, Hietala,
  Kastner, Mamat, McCutchen, Rungta, Shah, Torlak, and Wells]{disselkoen:cedar}
Craig Disselkoen, Aaron Eline, Shaobo He, Kyle Headley, Michael Hicks, Kesha
  Hietala, John Kastner, Anwar Mamat, Matt McCutchen, Neha Rungta, Bhakti Shah,
  Emina Torlak, and Andrew Wells.
\newblock How we built {Cedar}: A verification-guided approach.
\newblock In \emph{Companion Proceedings of the 32nd ACM International
  Conference on the Foundations of Software Engineering~(FSE)}, pages 351--357,
  Porto de Galinhas, Brazil, July 2024.

\bibitem[Dongol and Derrick(2015)]{DongolD15}
Brijesh Dongol and John Derrick.
\newblock Verifying linearisability: A comparative survey.
\newblock \emph{{ACM} Computing Surveys}, 48\penalty0 (2):\penalty0
  19:1--19:43, 2015.
\newblock \doi{10.1145/2796550}.

\bibitem[Dougherty et~al.(2026)Dougherty, von Hippel, Henniger, Shackleton, and
  Dodds]{dougherty:fvspec}
Quinn Dougherty, Max von Hippel, Simon Henniger, Hazel Shackleton, and Mike
  Dodds.
\newblock {FVSpec}: Real-world property-based tests as {Lean} challenges.
\newblock arXiv:2606.01008, 2026.
\newblock URL \url{https://arxiv.org/abs/2606.01008}.

\bibitem[{Etcd Developers}(2022)]{etcd:issue13766}
{Etcd Developers}.
\newblock Inconsistent revision and data occurs ({etcd} issue \#13766).
\newblock \url{https://github.com/etcd-io/etcd/issues/13766}, 2022.

\bibitem[{Etcd Developers}(2025{\natexlab{a}})]{etcd:issue20221}
{Etcd Developers}.
\newblock Watch on future revision might receive old events or notifications
  ({etcd} issue \#20221).
\newblock \url{https://github.com/etcd-io/etcd/issues/20221},
  2025{\natexlab{a}}.

\bibitem[{Etcd Developers}(2025{\natexlab{b}})]{etcd:issue20418}
{Etcd Developers}.
\newblock Stale reads caused by process pausing ({etcd} issue \#20418).
\newblock \url{https://github.com/etcd-io/etcd/issues/20418},
  2025{\natexlab{b}}.

\bibitem[{Etcd Developers}(2026{\natexlab{a}})]{etcd:api_guarantees}
{Etcd Developers}.
\newblock {KV API guarantees}.
\newblock \url{https://etcd.io/docs/v3.7/learning/api_guarantees/},
  2026{\natexlab{a}}.

\bibitem[{Etcd Developers}(2026{\natexlab{b}})]{etcd:performance}
{Etcd Developers}.
\newblock {etcd} performance.
\newblock \url{https://etcd.io/docs/v3.7/op-guide/performance/},
  2026{\natexlab{b}}.

\bibitem[{Etcd Developers}(2026{\natexlab{c}})]{etcd:robustness}
{Etcd Developers}.
\newblock {etcd robustness testing}.
\newblock \url{https://github.com/etcd-io/etcd/tree/main/tests/robustness},
  2026{\natexlab{c}}.

\bibitem[Fu et~al.(2026)Fu, Bai, Feng, and Chen]{fu2026distsql}
Zi-Xuan Fu, Jia-Ju Bai, Hong-Bo Feng, and Kang Chen.
\newblock One {DBMS}, two modes, and a bunch of bugs: Catching logic bugs in
  distributed {DBMSs} via differential testing.
\newblock \emph{Proceedings of the ACM on Management of Data}, 4\penalty0
  (1):\penalty0 59:1--59:24, 2026.
\newblock \doi{10.1145/3786673}.

\bibitem[{Google DeepMind}(2026)]{google:libsignal}
{Google DeepMind}.
\newblock Formal verification of the {Signal} protocol.
\newblock
  \url{https://deepmind.google/blog/formal-verification-signal-protocol},
  November 2026.

\bibitem[Gotsman and Yang(2013)]{GotsmanY13}
Alexey Gotsman and Hongseok Yang.
\newblock Linearizability with ownership transfer.
\newblock \emph{Logical Methods in Computer Science}, 9\penalty0 (3):\penalty0
  12, 2013.
\newblock \doi{10.2168/LMCS-9(3:12)2013}.

\bibitem[Hackett et~al.(2023)Hackett, Hosseini, Costa, Do, and
  Beschastnikh]{hackett:pgo}
Finn Hackett, Shayan Hosseini, Renato Costa, Matthew Do, and Ivan Beschastnikh.
\newblock Compiling distributed system models with {PGo}.
\newblock In \emph{Proceedings of the 28th International Conference on
  Architectural Support for Programming Languages and Operating
  Systems~(ASPLOS)}, pages 159--175, Vancouver, Canada, March 2023.

\bibitem[Hance et~al.(2020)Hance, Lattuada, Hawblitzel, Howell, Johnson, and
  Parno]{hance:veribetrkv}
Travis Hance, Andrea Lattuada, Chris Hawblitzel, Jon Howell, Rob Johnson, and
  Bryan Parno.
\newblock Storage systems are distributed systems (so verify them that way!).
\newblock In \emph{Proceedings of the 14th USENIX Symposium on Operating
  Systems Design and Implementation~(OSDI)}, pages 99--115, Virtual conference,
  November 2020.

\bibitem[{HashiCorp}(2026)]{hashicorp:raft-code}
{HashiCorp}.
\newblock raft: {Golang} implementation of the {Raft} consensus protocol.
\newblock \url{https://github.com/hashicorp/raft/tree/v1.8.0}, 2026.

\bibitem[Hawblitzel et~al.(2015)Hawblitzel, Howell, Kapritsos, Lorch, Parno,
  Roberts, Setty, and Zill]{hawblitzel:ironfleet}
Chris Hawblitzel, Jon Howell, Manos Kapritsos, Jacob~R. Lorch, Bryan Parno,
  Michael~L. Roberts, Srinath Setty, and Brian Zill.
\newblock {IronFleet}: Proving practical distributed systems correct.
\newblock In \emph{Proceedings of the 25th ACM Symposium on Operating Systems
  Principles~(SOSP)}, pages 1--17, Monterey, CA, October 2015.

\bibitem[Howard et~al.(2025)Howard, Kuppe, Ashton, Chamayou, and
  Crooks]{howard:scv}
Heidi Howard, Markus~A. Kuppe, Edward Ashton, Amaury Chamayou, and Natacha
  Crooks.
\newblock Smart casual verification of the {Confidential Consortium Framework}.
\newblock In \emph{Proceedings of the 22nd USENIX Symposium on Networked
  Systems Design and Implementation~(NSDI)}, pages 259--276, Philadelphia, PA,
  April 2025.

\bibitem[Hunt et~al.(2010)Hunt, Konar, Junqueira, and Reed]{hunt:zookeeper}
Patrick Hunt, Mahadev Konar, Flavio~P. Junqueira, and Benjamin Reed.
\newblock {ZooKeeper}: Wait-free coordination for internet-scale systems.
\newblock In \emph{Proceedings of the 2010 USENIX Annual Technical Conference},
  Boston, MA, June 2010.

\bibitem[{IMDEA Software Institute}(2026)]{ryabinin:swiftpaxos-code}
{IMDEA Software Institute}.
\newblock {SwiftPaxos}: prototype implementation, including {EPaxos}.
\newblock \url{https://github.com/imdea-software/swiftpaxos/tree/35c69365f1c7},
  2026.

\bibitem[Jaber et~al.(2026)Jaber, Jin, Kragl, Magnago, Petri, Tarrach, and
  Tasiran]{jaber:s3models}
Nouraldin Jaber, Dongyun Jin, Bernhard Kragl, Enrico Magnago, Gustavo Petri,
  Thorsten Tarrach, and Serdar Tasiran.
\newblock High fidelity models for large scale stateful services.
\newblock In \emph{Proceedings of the 20th USENIX Symposium on Operating
  Systems Design and Implementation~(OSDI)}, pages 1699--1714, Seattle, WA,
  July 2026.

\bibitem[Jiang and Su(2024)]{jiang2024eet}
Zu-Ming Jiang and Zhendong Su.
\newblock Detecting logic bugs in database engines via equivalent expression
  transformation.
\newblock In \emph{Proceedings of the 18th USENIX Symposium on Operating
  Systems Design and Implementation (OSDI)}, pages 821--835. USENIX
  Association, 2024.

\bibitem[Kaashoek and Zeldovich(2026)]{kaashoek:machcsl}
M.~Frans Kaashoek and Nickolai Zeldovich.
\newblock Extending concurrent separation logic to the hardware level to verify
  the {xv6} {OS} kernel on {RISC-V} with {AI} agents.
\newblock {arXiv:2609.04043 [cs.LO]}, September 2026.
\newblock Available at \url{https://arxiv.org/abs/2609.04043}.

\bibitem[Killian et~al.(2007)Killian, Anderson, Jhala, and
  Vahdat]{killian:macemc}
Charles Killian, James~W. Anderson, Ranjit Jhala, and Amin Vahdat.
\newblock Life, death, and the critical transition: Finding liveness bugs in
  systems code.
\newblock In \emph{Proceedings of the 4th USENIX Symposium on Networked Systems
  Design and Implementation~(NSDI)}, pages 243--256, Cambridge, MA, April 2007.

\bibitem[Kingsbury(2020)]{kingsbury:jepsen-etcd}
Kyle Kingsbury.
\newblock {Jepsen: etcd 3.4.3}.
\newblock \url{https://jepsen.io/analyses/etcd-3.4.3}, 2020.

\bibitem[Koh et~al.(2019)Koh, Li, Li, yao Xia, Beringer, Honor{\'e}, Mansky,
  Pierce, and Zdancewic]{koh:itreeserver}
Nicolas Koh, Yao Li, Yishuai Li, Li~yao Xia, Lennart Beringer, Wolf Honor{\'e},
  William Mansky, Benjamin~C. Pierce, and Steve Zdancewic.
\newblock From {C} to interaction trees: Specifying, verifying, and testing a
  networked server.
\newblock In \emph{Proceedings of the 8th International Conference on Certified
  Programs and Proofs}, pages 234--248, Cascais, Portugal, January 2019.

\bibitem[Krogh-Jespersen et~al.(2020)Krogh-Jespersen, Timany, Ohlenbusch,
  Gregersen, and Birkedal]{krogh-jespersen:aneris}
Morten Krogh-Jespersen, Amin Timany, Marit~Edna Ohlenbusch, Simon~Oddershede
  Gregersen, and Lars Birkedal.
\newblock Aneris: A mechanised logic for modular reasoning about distributed
  systems.
\newblock In \emph{Proceedings of the 29th European Symposium on
  Programming~(ESOP)}, pages 336--365, Dublin, Ireland, April 2020.

\bibitem[Lamport(1994)]{lamport:tla}
Leslie Lamport.
\newblock The temporal logic of actions.
\newblock \emph{ACM Transactions on Programming Languages and Systems},
  16\penalty0 (3):\penalty0 872--923, May 1994.

\bibitem[LeBlanc et~al.(2025)LeBlanc, Lorch, Hawblitzel, Huang, Tao, Zeldovich,
  and Chidambaram]{leblanc:power}
Hayley LeBlanc, Jacob~R. Lorch, Chris Hawblitzel, Cheng Huang, Yiheng Tao,
  Nickolai Zeldovich, and Vijay Chidambaram.
\newblock {PoWER} never corrupts: Tool-agnostic verification of crash
  consistency and corruption detection.
\newblock In \emph{Proceedings of the 19th USENIX Symposium on Operating
  Systems Design and Implementation~(OSDI)}, Boston, MA, July 2025.

\bibitem[Leesatapornwongsa et~al.(2014)Leesatapornwongsa, Hao, Joshi, Lukman,
  and Gunawi]{leesatapornwongsa:samc}
Tanakorn Leesatapornwongsa, Mingzhe Hao, Pallavi Joshi, Jeffrey~F. Lukman, and
  Haryadi~S. Gunawi.
\newblock {SAMC}: Semantic-aware model checking for fast discovery of deep bugs
  in cloud systems.
\newblock In \emph{Proceedings of the 11th USENIX Symposium on Operating
  Systems Design and Implementation~(OSDI)}, pages 399--414, Broomfield, CO,
  October 2014.

\bibitem[Lesani et~al.(2016)Lesani, Bell, and Chlipala]{lesani:chapar}
Mohsen Lesani, Christian~J. Bell, and Adam Chlipala.
\newblock Chapar: Certified causally consistent distributed key-value stores.
\newblock In \emph{Proceedings of the 43rd ACM Symposium on Principles of
  Programming Languages~(POPL)}, pages 357--370, St. Petersburg, FL, January
  2016.

\bibitem[Liang et~al.(2013)Liang, Hoffmann, Feng, and Shao]{LiangHFS13}
Hongjin Liang, Jan Hoffmann, Xinyu Feng, and Zhong Shao.
\newblock Characterizing progress properties of concurrent objects via
  contextual refinements.
\newblock In \emph{{CONCUR} 2013 -- Concurrency Theory: 24th International
  Conference}, volume 8052 of \emph{Lecture Notes in Computer Science}, pages
  227--241. Springer, 2013.
\newblock \doi{10.1007/978-3-642-40184-8_17}.

\bibitem[Liskov and Cowling(2012)]{liskov:vr-revisited}
Barbara Liskov and James Cowling.
\newblock Viewstamped replication revisited.
\newblock Technical Report MIT-CSAIL-TR-2012-021, MIT CSAIL, July 2012.

\bibitem[Lowe(2017)]{Lowe17}
Gavin Lowe.
\newblock Testing for linearizability.
\newblock \emph{Concurrency and Computation: Practice and Experience},
  29\penalty0 (4):\penalty0 e3928, 2017.
\newblock \doi{10.1002/cpe.3928}.

\bibitem[Lucas et~al.(2026)Lucas, Lynch, Tong, Champine, Straznickas,
  Distefano, Agrawal, {Ben Asher}, Berhanu, Howell, Jawhar, Rohlf, Zeldovich,
  Carlini, Agrawal, and Gross]{anthropic:formal-verification}
Keane Lucas, Aengus Lynch, Luna Tong, Luke Champine, Zygi Straznickas, Dino
  Distefano, Harshikaa Agrawal, Evyatar {Ben Asher}, Cheru Berhanu, Ava Howell,
  Sami Jawhar, Chris Rohlf, Nickolai Zeldovich, Nicholas Carlini, Rajashree
  Agrawal, and Jason Gross.
\newblock {LLMs} are making formal software verification feasible at a much
  larger scale.
\newblock \url{https://www.anthropic.com/research/formal-verification}, October
  2026.

\bibitem[McKeeman(1998)]{mckeeman1998differential}
William~M. McKeeman.
\newblock Differential testing for software.
\newblock \emph{Digital Technical Journal}, 10\penalty0 (1):\penalty0 100--107,
  1998.

\bibitem[McMillan and Padon(2020)]{mcmillan:ivy}
Kenneth~L. McMillan and Oded Padon.
\newblock Ivy: A multi-modal verification tool for distributed algorithms.
\newblock In \emph{Proceedings of the 32nd International Conference on Computer
  Aided Verification~(CAV)}, pages 190--202, Los Angeles, CA, July 2020.

\bibitem[Memarian et~al.(2025)Memarian, Simner, Kaloper-Mer{\v{s}}injak,
  P{\'e}rami, and Sewell]{memarian2025pkvm}
Kayvan Memarian, Ben Simner, David Kaloper-Mer{\v{s}}injak, Thibaut P{\'e}rami,
  and Peter Sewell.
\newblock Ghost in the {Android} shell: Pragmatic test-oracle specification of
  a production hypervisor.
\newblock In \emph{ACM Symposium on Operating Systems Principles~(SOSP)},
  Seoul, Republic of Korea, October 2025.
\newblock \doi{10.1145/3731569.3764817}.

\bibitem[Moraru et~al.(2013)Moraru, Andersen, and Kaminsky]{moraru:epaxos}
Iulian Moraru, David~G. Andersen, and Michael Kaminsky.
\newblock There is more consensus in egalitarian parliaments.
\newblock In \emph{Proceedings of the 24th ACM Symposium on Operating Systems
  Principles~(SOSP)}, pages 358--372, Farmington, PA, November 2013.

\bibitem[Newcombe et~al.(2015)Newcombe, Rath, Zhang, Munteanu, Brooker, and
  Deardeuff]{newcombe:aws-formal}
Chris Newcombe, Tim Rath, Fan Zhang, Bogdan Munteanu, Marc Brooker, and Michael
  Deardeuff.
\newblock How {Amazon Web Services} uses formal methods.
\newblock \emph{Communications of the ACM}, 58\penalty0 (4):\penalty0 66--73,
  April 2015.

\bibitem[Ongaro and Ousterhout(2014)]{ongaro:raft}
Diego Ongaro and John Ousterhout.
\newblock In search of an understandable consensus algorithm.
\newblock In \emph{Proceedings of the 2014 USENIX Annual Technical Conference},
  pages 305--319, Philadelphia, PA, June 2014.

\bibitem[Padhye and Wayne(2026)]{padhye:antithesis-raft}
Rohan Padhye and Hillel Wayne.
\newblock Verifying formal models of {Raft} implementations.
\newblock Antithesis blog,
  \url{https://antithesis.com/blog/2026/verifying-formal-models/}, November
  2026.

\bibitem[Pan(2023)]{pan:rabia-code}
Haochen Pan.
\newblock Rabia: Simplifying state-machine replication through randomization.
\newblock \url{https://github.com/haochenpan/rabia/tree/bcc5545fde5e}, 2023.

\bibitem[Pan et~al.(2021)Pan, Tuglu, Zhou, Wang, Shen, Zheng, Tassarotti,
  Tseng, and Palmieri]{pan:rabia}
Haochen Pan, Jesse Tuglu, Neo Zhou, Tianshu Wang, Yicheng Shen, Xiong Zheng,
  Joseph Tassarotti, Lewis Tseng, and Roberto Palmieri.
\newblock Rabia: Simplifying state-machine replication through randomization.
\newblock In \emph{Proceedings of the 28th ACM Symposium on Operating Systems
  Principles~(SOSP)}, Virtual conference, October 2021.

\bibitem[Paraskevopoulou et~al.(2015)Paraskevopoulou, Hri{\c{t}}cu,
  D{\'e}n{\`e}s, Lampropoulos, and Pierce]{paraskevopoulou:fpbt}
Zoe Paraskevopoulou, C{\u{a}}t{\u{a}}lin Hri{\c{t}}cu, Maxime D{\'e}n{\`e}s,
  Leonidas Lampropoulos, and Benjamin~C. Pierce.
\newblock Foundational property-based testing.
\newblock In \emph{Proceedings of the 6th International Conference on
  Interactive Theorem Proving}, pages 325--343, Nanjing, China, August 2015.

\bibitem[Pereira et~al.(2025)Pereira, Klenze, Giampietro, Limbeck,
  Spiliopoulos, Wolf, Eilers, Sprenger, Basin, M{\"{u}}ller, and
  Perrig]{pereira:verified-scion}
Jo{\~{a}}o~C. Pereira, Tobias Klenze, Sofia Giampietro, Markus Limbeck,
  Dionysios Spiliopoulos, Felix Wolf, Marco Eilers, Christoph Sprenger,
  David~A. Basin, Peter M{\"{u}}ller, and Adrian Perrig.
\newblock Protocols to code: Formal verification of a secure next-generation
  internet router.
\newblock In \emph{Proceedings of the 32nd ACM Conference on Computer and
  Communications Security~(CCS)}, pages 1469--1483, Taipei, Taiwan, October
  2025.

\bibitem[Preston(2022)]{preston:go-craq-code}
Des Preston.
\newblock go-craq: {CRAQ} (chain replication with apportioned queries) in {Go}.
\newblock \url{https://github.com/despreston/go-craq/tree/ab755668e6c4}, 2022.

\bibitem[Qiu et~al.(2024)Qiu, Kim, Shin, Kim, Honor{\'e}, and Shao]{qiu:lido}
Longfei Qiu, Yoonseung Kim, Ji-Yong Shin, Jieung Kim, Wolf Honor{\'e}, and
  Zhong Shao.
\newblock {LiDO}: Linearizable {Byzantine} distributed objects with
  refinement-based liveness proofs.
\newblock In \emph{Proceedings of the 45th ACM SIGPLAN Conference on
  Programming Language Design and Implementation~(PLDI)}, Copenhagen, Denmark,
  June 2024.

\bibitem[Rahli et~al.(2018)Rahli, Vukotic, V{\"{o}}lp, and
  Ver{\'{\i}}ssimo]{rahli:velisarios}
Vincent Rahli, Ivana Vukotic, Marcus V{\"{o}}lp, and Paulo Ver{\'{\i}}ssimo.
\newblock Velisarios: {Byzantine} fault-tolerant protocols powered by {Coq}.
\newblock In \emph{Proceedings of the 27th European Symposium on
  Programming~(ESOP)}, pages 619--650, Thessaloniki, Greece, April 2018.

\bibitem[Rigger and Su(2020{\natexlab{a}})]{rigger2020norec}
Manuel Rigger and Zhendong Su.
\newblock Detecting optimization bugs in database engines via non-optimizing
  reference engine construction.
\newblock In \emph{Proceedings of the 28th ACM Joint Meeting on European
  Software Engineering Conference and Symposium on the Foundations of Software
  Engineering (ESEC/FSE)}, pages 1140--1152. ACM, 2020{\natexlab{a}}.
\newblock \doi{10.1145/3368089.3409710}.

\bibitem[Rigger and Su(2020{\natexlab{b}})]{rigger2020tlp}
Manuel Rigger and Zhendong Su.
\newblock Finding bugs in database systems via query partitioning.
\newblock \emph{Proceedings of the ACM on Programming Languages}, 4\penalty0
  (OOPSLA):\penalty0 211:1--211:30, 2020{\natexlab{b}}.
\newblock \doi{10.1145/3428279}.

\bibitem[Rinetzky et~al.(2007)Rinetzky, Poetzsch-Heffter, Ramalingam, Sagiv,
  and Yahav]{RinetzkyPRSY07}
Noam Rinetzky, Arnd Poetzsch-Heffter, Ganesan Ramalingam, Mooly Sagiv, and Eran
  Yahav.
\newblock Modular shape analysis for dynamically encapsulated programs.
\newblock In \emph{Programming Languages and Systems: 16th European Symposium
  on Programming ({ESOP})}, volume 4421 of \emph{Lecture Notes in Computer
  Science}, pages 220--236. Springer, 2007.
\newblock \doi{10.1007/978-3-540-71316-6_16}.

\bibitem[Ryabinin et~al.(2024)Ryabinin, Gotsman, and
  Sutra]{ryabinin:swiftpaxos}
Fedor Ryabinin, Alexey Gotsman, and Pierre Sutra.
\newblock {SwiftPaxos}: Fast geo-replicated state machines.
\newblock In \emph{Proceedings of the 21st USENIX Symposium on Networked
  Systems Design and Implementation~(NSDI)}, Santa Clara, CA, April 2024.

\bibitem[Ryabinin et~al.(2025)Ryabinin, Gotsman, and
  Sutra]{ryabinin:epaxos-star}
Fedor Ryabinin, Alexey Gotsman, and Pierre Sutra.
\newblock Making democracy work: Fixing and simplifying {Egalitarian Paxos}.
\newblock In \emph{Proceedings of the 29th International Conference on
  Principles of Distributed Systems~(OPODIS)}, Ia{\c{s}}i, Romania, December
  2025.

\bibitem[Sharma et~al.(2023)Sharma, Jung, Tassarotti, Kaashoek, and
  Zeldovich]{sharma:grove}
Upamanyu Sharma, Ralf Jung, Joseph Tassarotti, M.~Frans Kaashoek, and Nickolai
  Zeldovich.
\newblock Grove: a separation-logic library for verifying distributed systems.
\newblock In \emph{Proceedings of the 29th ACM Symposium on Operating Systems
  Principles~(SOSP)}, Koblenz, Germany, October 2023.

\bibitem[Slutz(1998)]{slutz1998rags}
Donald~R. Slutz.
\newblock Massive stochastic testing of {SQL}.
\newblock In \emph{Proceedings of the 24th International Conference on Very
  Large Data Bases (VLDB)}, pages 618--622. Morgan Kaufmann, 1998.

\bibitem[Srivastava(2023)]{srivastava:go-vsr-code}
Utkarsh Srivastava.
\newblock go-vsr: {Viewstamped Replication} implementation in {Go}.
\newblock \url{https://github.com/tangledbytes/go-vsr/tree/62b1f88082d5}, 2023.

\bibitem[Sun et~al.(2024)Sun, Ma, Gu, Ma, Chajed, Howell, Lattuada, Padon,
  Suresh, Szekeres, and Xu]{sun:anvil}
Xudong Sun, Wenjie Ma, Jiawei~Tyler Gu, Zicheng Ma, Tej Chajed, Jon Howell,
  Andrea Lattuada, Oded Padon, Lalith Suresh, Adriana Szekeres, and Tianyin Xu.
\newblock Anvil: Verifying liveness of cluster management controllers.
\newblock In \emph{Proceedings of the 18th USENIX Symposium on Operating
  Systems Design and Implementation~(OSDI)}, Santa Clara, CA, July 2024.

\bibitem[Tang et~al.(2024)Tang, Sun, Huang, Wei, Ouyang, and
  Ma]{tang:sandtable}
Ruize Tang, Xudong Sun, Yu~Huang, Yuyang Wei, Lingzhi Ouyang, and Xiaoxing Ma.
\newblock {SandTable}: Scalable distributed system model checking with
  specification-level state exploration.
\newblock In \emph{Proceedings of the 19th ACM EuroSys Conference}, pages
  736--753, Athens, Greece, April 2024.

\bibitem[Taube et~al.(2018)Taube, Losa, McMillan, Padon, Sagiv, Shoham, Wilcox,
  and Woos]{taube:ivy-modularity}
Marcelo Taube, Giuliano Losa, Kenneth~L. McMillan, Oded Padon, Mooly Sagiv,
  Sharon Shoham, James~R. Wilcox, and Doug Woos.
\newblock Modularity for decidability of deductive verification with
  applications to distributed systems.
\newblock In \emph{Proceedings of the 39th ACM SIGPLAN Conference on
  Programming Language Design and Implementation~(PLDI)}, pages 662--677,
  Philadelphia, PA, June 2018.

\bibitem[Tennage et~al.(2023)Tennage, Basescu, Kokoris-Kogias, Syta, Jovanovic,
  Estrada-Gali{\~n}anes, and Ford]{tennage:quepaxa}
Pasindu Tennage, Cristina Basescu, Lefteris Kokoris-Kogias, Ewa Syta, Philipp
  Jovanovic, Vero Estrada-Gali{\~n}anes, and Bryan Ford.
\newblock {QuePaxa}: Escaping the tyranny of timeouts in consensus.
\newblock In \emph{Proceedings of the 29th ACM Symposium on Operating Systems
  Principles~(SOSP)}, Koblenz, Germany, October 2023.

\bibitem[Terrace and Freedman(2009)]{terrace:craq}
Jeff Terrace and Michael~J. Freedman.
\newblock Object storage on {CRAQ}: High-throughput chain replication for
  read-mostly workloads.
\newblock In \emph{Proceedings of the 2009 USENIX Annual Technical Conference},
  San Diego, CA, June 2009.

\bibitem[Tillmann and Schulte(2005)]{tillmann:put}
Nikolai Tillmann and Wolfram Schulte.
\newblock Parameterized unit tests.
\newblock In \emph{Proceedings of the 10th European Software Engineering
  Conference held jointly with the 13th ACM SIGSOFT International Symposium on
  the Foundations of Software Engineering~(FSE)}, pages 253--262, Lisbon,
  Portugal, September 2005.

\bibitem[Vafeiadis(2010)]{Vafeiadis10}
Viktor Vafeiadis.
\newblock Automatically proving linearizability.
\newblock In Tayssir Touili, Byron Cook, and Paul~B. Jackson, editors,
  \emph{Computer Aided Verification: 22nd International Conference ({CAV})},
  volume 6174 of \emph{Lecture Notes in Computer Science}, pages 450--464.
  Springer, 2010.
\newblock \doi{10.1007/978-3-642-14295-6_40}.

\bibitem[Wilcox et~al.(2015)Wilcox, Woos, Panchekha, Tatlock, Wang, Ernst, and
  Anderson]{wilcox:verdi}
James~R. Wilcox, Doug Woos, Pavel Panchekha, Zachary Tatlock, Xi~Wang,
  Michael~D. Ernst, and Thomas Anderson.
\newblock Verdi: A framework for implementing and formally verifying
  distributed systems.
\newblock In \emph{Proceedings of the 36th ACM SIGPLAN Conference on
  Programming Language Design and Implementation~(PLDI)}, pages 357--368,
  Portland, OR, June 2015.

\bibitem[Wolf et~al.(2021)Wolf, Arquint, Clochard, Oortwijn, Pereira, and
  M{\"{u}}ller]{wolf:gobra}
Felix~A. Wolf, Linard Arquint, Martin Clochard, Wytse Oortwijn,
  Jo{\~{a}}o~Carlos Pereira, and Peter M{\"{u}}ller.
\newblock Gobra: Modular specification and verification of {Go} programs.
\newblock In \emph{Proceedings of the 33rd International Conference on Computer
  Aided Verification~(CAV)}, Los Angeles, CA, July 2021.

\bibitem[Woos et~al.(2016)Woos, Wilcox, Anton, Tatlock, Ernst, and
  Anderson]{woos:verdi-raft}
Doug Woos, James~R. Wilcox, Steve Anton, Zachary Tatlock, Michael~D. Ernst, and
  Thomas Anderson.
\newblock Planning for change in a formal verification of the {Raft} consensus
  protocol.
\newblock In \emph{Proceedings of the 5th International Conference on Certified
  Programs and Proofs}, pages 154--165, St. Petersburg, FL, January 2016.

\bibitem[Yang et~al.(2025)Yang, Li, Misu, Yao, Cui, Gong, Hawblitzel, Lahiri,
  Lorch, Lu, Yang, Zhou, and Lu]{yang:autoverus}
Chenyuan Yang, Xuheng Li, Md~Rakib~Hossain Misu, Jianan Yao, Weidong Cui, Yeyun
  Gong, Chris Hawblitzel, Shuvendu Lahiri, Jacob~R. Lorch, Shuai Lu, Fan Yang,
  Ziqiao Zhou, and Shan Lu.
\newblock {AutoVerus}: Automated proof generation for {Rust} code.
\newblock In \emph{Proceedings of the 40th Annual ACM Conference on
  Object-Oriented Programming, Systems, Languages, and Applications~(OOPSLA)},
  Singapore, October 2025.
\newblock \doi{10.1145/3763174}.

\bibitem[Yang et~al.(2009)Yang, Chen, Wu, Xu, Liu, Lin, Yang, Long, Zhang, and
  Zhou]{yang:modist}
Junfeng Yang, Tisheng Chen, Ming Wu, Zhilei Xu, Xuezheng Liu, Haoxiang Lin, Mao
  Yang, Fan Long, Lintao Zhang, and Lidong Zhou.
\newblock \textsc{MoDist}: Transparent model checking of unmodified distributed
  systems.
\newblock In \emph{Proceedings of the 6th USENIX Symposium on Networked Systems
  Design and Implementation~(NSDI)}, pages 213--228, Boston, MA, April 2009.

\bibitem[Yang et~al.(2011)Yang, Chen, Eide, and Regehr]{yang2011csmith}
Xuejun Yang, Yang Chen, Eric Eide, and John Regehr.
\newblock Finding and understanding bugs in {C} compilers.
\newblock In \emph{Proceedings of the 32nd ACM SIGPLAN Conference on
  Programming Language Design and Implementation (PLDI)}, pages 283--294, 2011.
\newblock \doi{10.1145/1993498.1993532}.

\bibitem[Yu et~al.(1999)Yu, Manolios, and Lamport]{yu:tlc}
Yuan Yu, Panagiotis Manolios, and Leslie Lamport.
\newblock Model checking {TLA+} specifications.
\newblock In \emph{Correct Hardware Design and Verification Methods (CHARME)},
  volume 1703 of \emph{Lecture Notes in Computer Science}, pages 54--66.
  Springer, 1999.

\bibitem[Zhou et~al.(2021)Zhou, Xu, Shraer, Namasivayam, Miller, Tschannen,
  Atherton, Beamon, Sears, Leach, Rosenthal, Dong, Wilson, Collins, Scherer,
  Grieser, Liu, Moore, Muppana, Su, and Yadav]{zhou:foundationdb}
Jingyu Zhou, Meng Xu, Alexander Shraer, Bala Namasivayam, Alex Miller, Evan
  Tschannen, Steve Atherton, Andrew~J. Beamon, Rusty Sears, John Leach, Dave
  Rosenthal, Xin Dong, Will Wilson, Ben Collins, David Scherer, Alec Grieser,
  Young Liu, Alvin Moore, Bhaskar Muppana, Xiaoge Su, and Vishesh Yadav.
\newblock {FoundationDB}: A distributed unbundled transactional key value
  store.
\newblock In \emph{Proceedings of the 2021 ACM SIGMOD International Conference
  on Management of Data}, pages 2653--2666, Virtual conference, June 2021.

\end{thebibliography}
\bibliographystyle{plainnat}

\end{document}